%% file: main.tex
\pdfoutput=1

 \documentclass[sigconf,10pt]{acmart}
\makeatletter\def\@ACM@checkaffil{}\makeatother %

\usepackage{subcaption}
\usepackage{enumitem}
\usepackage{amsfonts,amsmath,amsthm}
\usepackage{xurl}

\usepackage{algorithm} \usepackage{algpseudocode}
\usepackage{makecell}
\usepackage{xcolor}
   \usepackage{xspace}
   \newcommand{\sysname}{Conversation FM\xspace}

\usepackage{multirow}

\usepackage[normalem]{ulem}

\AtBeginDocument{%
  }

\renewcommand\footnotetextcopyrightpermission[1]{} %

\newcommand{\xref}[1]{\S\ref{#1}}

\newcommand{\squishlist}{\begin{itemize}[itemsep=1pt,parsep=2pt,topsep=3pt,partopsep=0pt,leftmargin=0em, itemindent=1em,labelwidth=1em,labelsep=0.5em]}
\newcommand{\squishend}{\end{itemize}}

\setcopyright{none}                 %
\renewcommand\footnotetextcopyrightpermission[1]{} %

\begin{document}

\title{{Conversation FM: Tuning into Any Conversation in   Acoustic Spaces}}

\renewcommand{\shorttitle}{Conversation FM}

\acmConference[Conversation FM]{}{December}{2026}

\newif\ifshowrevisions \showrevisionstrue
\ifshowrevisions
  \DeclareRobustCommand{\revdel}[1]{\sout{#1}}
  \DeclareRobustCommand{\revadd}[1]{{\color{red}#1}}
  \DeclareRobustCommand{\revchg}[2]{\sout{#1} {\color{red}#2}}
\else
  \DeclareRobustCommand{\revdel}[1]{}
  \DeclareRobustCommand{\revadd}[1]{#1}
  \DeclareRobustCommand{\revchg}[2]{#2}
\fi

\author{Liu Yang,$^{1,2}$ Jinzhu Chen,$^3$ Kamran Ali,$^3$ Fan Bai,$^3$  and Shyamnath Gollakota$^1$}
\affiliation{
{$^1$University of Washington}, 
{$^2$Zhejiang University}, 
{$^3$General Motors} 
}

\settopmatter{printfolios=true}

\renewcommand{\shortauthors}{Yang, Chen, Ali, Bai and Gollakota}

\begin{teaserfigure}
  \centering
  \includegraphics[width=0.8\textwidth]{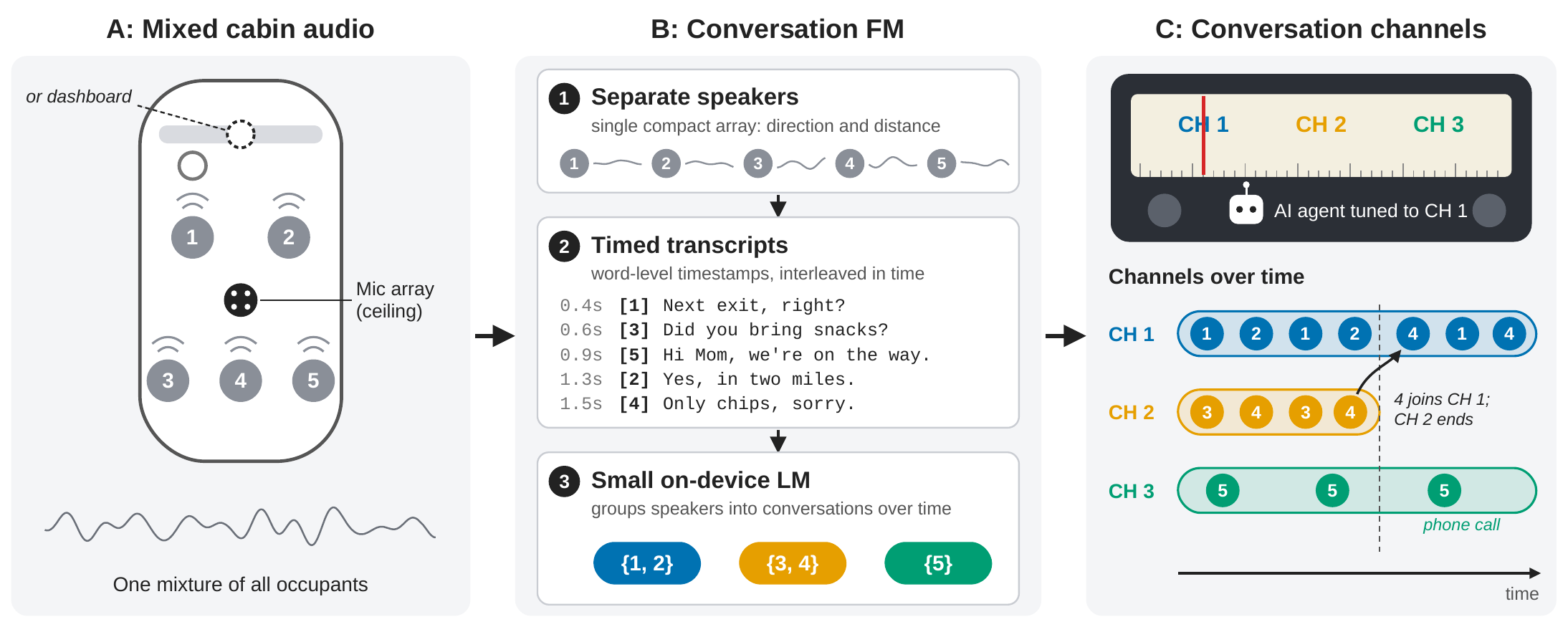}
  \vskip -0.24in
  \caption{\textbf{\sysname tunes into any conversation in a shared space, like a radio station.}  \textnormal{(A) A single compact microphone array captures one mixture of everyone in the space, whether mounted on the ceiling or dashboard of a car. (B) \sysname separates each speaker, transcribes their speech with  timestamps, and uses a small on-device language model to group speakers into conversations. (C) The result is a set of conversation channels that an AI agent or a user can tune into. Channels change over time: here, person~4 leaves one conversation to join another without moving, that conversation ends, and person~5 holds a phone call as a conversation of their own.}}
  \label{fig:teaser}
\end{teaserfigure}

\input{abstract-2}

\maketitle

\input{intro-2}
\input{related-1}

\input{system-1}

\input{separation-2}

\input{implementation-1}

\input{conversation-1}

\input{evaluation-3}

\input{discuss-1}
\bibliographystyle{ACM-Reference-Format}
\bibliography{refs}

\appendix

\input{appendix-1}

\end{document}

%% file: abstract-2.tex
\begin{abstract}
We present \sysname, a novel system that separates every conversation in a shared acoustic space into its own stream using audio alone, so that users and AI agents can tune into the conversation they choose, like a radio station. Our key insight is that people in the same conversation coordinate when they speak and what they say, while people in different conversations do not. \sysname separates speakers with a single compact microphone array, transcribes each stream with word-level timestamps, and uses a small fine-tuned language model to group speakers into conversations. It estimates the number of conversations on the fly, handles groups of variable size, including a person on a phone call, and follows people as they move between conversations. We deploy \sysname in a car and compare mounting the array on the ceiling and on the dashboard, where occupants at the same angle must be separated by distance. In about {2.5}\,h of natural, concurrent conversations among {up to} four people in the car, \sysname reduces the word error rate with two to four simultaneous talkers from over 90\% to 7.8--16.1\%, and gets every conversation right in 85.4\% and 82.5\% of decisions with the ceiling and dashboard arrays, including phone calls, merges, splits and switches. Its 0.6B-parameter grouping model also outperforms a 552B-parameter language model across multiple conditions. {System demo: \url{https://youtu.be/2xAdnHCugEQ}}
\end{abstract}

%% file: intro-2.tex
\newcommand{\chg}[1]{\textcolor{red}{#1}}
  \newcommand{\del}[1]{\textcolor{red}{\sout{#1}}}

\section{Introduction}
\label{sec:intro}

 Shared acoustic spaces are rarely quiet. In a car, the driver discusses the route with the front passenger while two children in the back argue about a game. At a dinner table, six friends splinter into two side conversations and then merge again. In shared rides and  open offices, several conversations unfold at the same time, within a few feet of each other. Humans navigate these spaces: we pick the conversation we care about, follow it, and tune out the rest.

 Today's voice agents and mobile devices cannot. They hear a single acoustic mixture and treat it as one stream. A voice assistant in a car {or on a kitchen table} transcribes everyone at once. It cannot tell that the driver is talking to the passenger and not to the children, and it has no way to join just one of the conversations {around it}. Even systems that separate individual speakers stop short of this goal: they tell us \emph{who said what}, but not \emph{who is talking to whom}.

 In this paper, we ask the following question: can we take the audio of multiple  interfering conversations and decompose it into its constituent conversations, so that a user or an AI agent can tune into any one of them? Doing so would enable new multi-party interactions—starting with an in-car agent that follows and assists only the driver's conversation. Beyond the cabin, this framing could also point toward future research on earbuds and hearing aids that isolate a wearer's conversation from neighboring tables, or meeting tools that disentangle side conversations into distinct transcripts.

Prior work falls short of this vision. Conversation-aware hearing systems isolate only the wearer's own conversation: they anchor on the wearer's speech, rely on speech timing alone, and require the listener to wear the device~\cite{chen2024tce,hu2025proactive}. The CHiME-9 MCoRec challenge~\cite{nguyen2025mcorec} asks which speakers are talking with whom, but it relies on video and assigns each speaker a single conversation for the entire session~\cite{klement2026but}. In-car systems, meanwhile, separate occupants with a microphone in every seat zone, but treat each occupant's speech only as a command or as audio to transcribe~\cite{chen2025lszone,han2025cabinsep}. None of these systems separates every conversation in a shared acoustic space using audio alone.
 
In this paper, we explore four key research questions:
\begin{enumerate}
    \item Can a single compact microphone array, mounted where it fits in a car, separate every {speaker}, including speakers who lie at the same angle?

    \item Once speakers are separated, can we determine which conversation each one belongs to, when people sitting side by side may be in different conversations and people sitting far apart may be in the same one?
    \item Can we track conversations whose number is unknown and changes over time, as people drift between them and conversations split and merge?
    \item Can  this run in real time on-device, so that private  conversations in a car or a home never leave it?
\end{enumerate}

 We present \sysname, to our knowledge the first system that separates every conversation in a shared acoustic space into its own stream using audio alone. Much like an FM radio separates the airwaves into stations that a listener can tune into, \sysname separates a multi-party acoustic scene into \emph{conversation channels} (Fig.~\ref{fig:teaser}), each containing only the people talking with each other.

 Our technical contributions are:
 
\squishlist
    \item \textbf{Single-array seat separation.} Prior in-car systems primarily place a microphone in every seat zone~\cite{chen2025lszone,han2025cabinsep}. \sysname instead uses one compact four-microphone array, and we study the two mounting points available in most cars. From the ceiling, each seat lies in a distinct direction; from the dashboard, the driver and the passenger behind the driver differ by only about 12$^\circ$ in azimuth, so direction alone cannot tell them apart. We address this with a seat-conditioned network that steers the array toward each seat and conditions on its row, so that the same network can extract a near or far talker from the same direction. It separates all seats jointly, with outputs that must sum to the mixture, so one person's speech cannot appear in two seats, and a detection head that sees all seats at once determines which are active. The 0.72M-parameter network processes 40\,ms chunks and is trained on recordings made in the car.

    \item \textbf{Grouping by timing and content.} People in a conversation take turns with short gaps and answer each other's questions, while people in different conversations speak independently~\cite{sacks1974turntaking,stivers2009universals}. Prior conversation-aware hearing systems use timing alone~\cite{chen2024tce,hu2025proactive}, and closely timed turn changes across conversations confuse them~\cite{hu2025proactive}. We instead write timing into text: \sysname transcribes each stream with word-level timestamps and interleaves all streams into one timed transcript, so that a language model can weigh turn-taking and content together. The model outputs one conversation label per stream, so it needs no anchor speaker and can produce a variable number of conversations, including a conversation of one.

    \item \textbf{Training for dynamic conversations.}  Since no dataset contains concurrent, changing conversations with per-person transcripts, we compose them from single-conversation corpora while removing shortcuts the model could exploit, such as cut-off speech, recording style and unrelated topics. We create joins, leaves, pauses, phone calls, switches, merges and splits by rearranging real speech, never altering it, and label membership by participation, so that a backchannel does not make a person a member and a passing remark is not a switch. Finally, we simulate leakage from separation and recognition errors so that the model can generalize.

    \item \textbf{A small on-device language model.} Language models with hundreds of billions of parameters can group speakers from their transcripts~\cite{jiang2026ustc,klement2026but}, but they cannot run locally, and sending private conversations to the cloud raises privacy and latency concerns. We fine-tune Qwen3-0.6B, which regroups the streams every 10\,s from the preceding 150\,s of transcript. It outperforms a 552B-parameter model in every static condition we evaluate, and runs on-device, so conversations never need to leave the device.
\squishend

\noindent\textbf{Key findings.} We deploy \sysname in a car with the array on the ceiling or the dashboard. We evaluate each component, separation under in-car noise and speech from outside the car, and grouping on composed conversations with crosstalk and recognition errors, and then the full system on about 2.5\,h of natural, unscripted conversations among people in the car. Our results are:

\begin{itemize}
    \item \textbf{Single-array separation.} With up to five concurrent talkers, our system  identifies the active seats in 96.3\% (dashboard) and 99.0\% (ceiling) of mixtures. It also  runs in real time  on one  core  on a OnePlus 15 phone (see~\xref{sec:eval_runtime} for details).

        \item \textbf{Timing and content.} \sysname gets every conversation right in 90.7\% of decisions, compared to 84.3\% with timing alone, as in prior conversation-aware hearing systems, and 78.3\% with content alone. With crosstalk and recognition errors, it achieves 82.2\%, compared to 60.3\% and 63.1\%.

            \item \textbf{Dynamic conversations.} After a person switches conversations, our system  catches up fastest: 10--20\,s after the switch, it is right in 78.7\% of decisions, compared to 64.3\% with timing alone. It also outperforms timing alone on phone calls, joins, leaves and merges.

                \item \textbf{A small on-device model.} Our 0.6B-parameter model outperforms DeepSeek-V4.1-Flash, a 552B-parameter model, in every static condition (e.g., 87.6\% vs.\ 75.0\% under crosstalk) and in six of seven event types. On a phone, the full system keeps up with the conversation. %

\end{itemize}
Looking ahead, conversation FM as a concept applies wherever a multi-microphone device hears several conversations at once:  meeting rooms, shared rides, and wearables such as smart glasses and hearing aids (\S\ref{sec:discussion}). We envision AI agents that do not just respond to commands but follow the conversations around them, tuning into the right one at the right moment. \sysname takes an important first step toward this vision.

%% file: related-1.tex
\section{Related Work}
\label{sec:related}

\vspace{0.3em}
\noindent\textbf{Conversation-aware hearing systems.} Target conversation extraction~\cite{chen2024tce} showed that turn-taking dynamics can extract a conversation given the speaker embedding of one participant, but it operates offline. Proactive hearing assistants~\cite{hu2025proactive} bring this to real-time egocentric audio: they use the wearer's own speech as an anchor to find conversation partners and suppress partners who leave. Both these  depend on this anchor and only use the timing information, and so they isolate only the wearer's conversation and degrade when the wearer stays silent for long. CoHear~\cite{he2026cohear} forms conversation groups using a network of earphones worn by the participants. Meta's Conversation Focus~\cite{meta2025conversationfocus}, despite its name, performs beamforming and  amplifies the person  the wearer is looking at. Other  systems let users select what they hear by sound class~\cite{veluri2023semantic,oh2026aurchestra}, by enrolling a target speaker~\cite{veluri2024lookonce}, or by distance~\cite{chen2024soundbubbles}. All of these   serve the listener's own conversation and require wearing a device. \sysname instead separates every conversation in a shared space from a single device, without an anchor speaker, so that a user or an AI agent can tune into any one of them.

 \vspace{0.3em}
\noindent\textbf{Recognizing concurrent conversations.} The problem of  who is talking to whom dates back to the Mad Hatter's Cocktail Party~\cite{aoki2003madhatter}. Most recently, the CHiME-9 MCoRec challenge~\cite{nguyen2025mcorec} asks systems to determine who speaks when, what, and with whom in recordings. MCoRec, however, frames this as a video problem. Each session is captured by a single 360$^\circ$ camera whose built-in microphone provides the only audio, and every participant is handed to the system as a face track. With no microphone array, speakers must be isolated using lip and face cues: audio-only baselines exceed 100\% word error rate~\cite{nguyen2025mcorec}, and top entries rely on audio-visual target-speaker processing~\cite{jiang2026ustc,klement2026but}. Grouping is likewise a session-level task. Because groups in the dataset never change, each speaker receives a single conversation label for the whole six-minute session~\cite{nguyen2025mcorec}, by prompting large language models with the full timestamped transcripts~\cite{jiang2026ustc}, by estimating topic similarity with a 122B-parameter model~\cite{klement2026but}, or from mutual gaze in the video~\cite{li2026gaze}. 

 \sysname differs from this prior work  on multiple axes. It discovers and separates speakers with a microphone array rather than a camera, so it needs neither video nor a list of participants. It assigns speakers to conversations continuously as the conversations unfold, so it follows people who move from one group to another. And it does so with a small language model that runs on the device.

\vspace{0.3em}
\noindent\textbf{Speech separation and diarization.} Speech separation methods~\cite{chen2020css,wang2026ctr,acousticswarm} separate overlapping speakers in meetings. Diarization  answers who spoke when and what~\cite{lee2013sociophone}. \cite{wang2024diarizationlm} showed that a fine-tuned LLM can correct speaker labels from a compact text representation of a diarized transcript, and end-to-end speech LLMs now produce timestamped, speaker-attributed transcripts directly~\cite{lin2026speakerreasoner}. A recent evaluation found that LLM-based systems are competitive with two speakers but degrade as the number of speakers and the amount of overlap grow, while modular pipelines remain more robust~\cite{tawara2026whospoke}. \sysname builds on this, but it answers the question they leave open: who is talking with whom. %
 
\vspace{0.3em}
\noindent\textbf{Conversation disentanglement and turn-taking.} In text chat, conversation disentanglement assigns interleaved messages to separate threads~\cite{elsner2008disentanglement,kummerfeld2019disentanglement}. Text chat, however, carries neither overlapping speech nor the timing between turns. Conversation analysis shows that participants coordinate turns with short gaps and little overlap~\cite{sacks1974turntaking,stivers2009universals}, and that one conversation can split into several concurrent ones, a process known as schisming~\cite{egbert1997schisming}. \sysname combines timing and content, and its time-varying grouping  follows  such splits as well as people who move between conversations.

\vspace{0.3em}
\noindent\textbf{Agents in multi-party conversations.} LlamaPIE~\cite{chen2025llamapie} provides proactive in-ear assistance during live human conversations, and recent work explores when a voice agent should take the floor in multi-party settings~\cite{jarvis,mitra2026moderatorlm}. These agents assume they already hear a clean version of the conversation they assist. \sysname provides this front end in shared spaces by giving an agent the stream of all the conversations it can  follow.

\vspace{0.3em}
\noindent\textbf{In-vehicle speech systems.} Most in-car speech separation divides the cabin into seat zones and places a microphone in each zone, so that each occupant's speech can be assigned to their zone~\cite{chen2025lszone,han2025cabinsep}. The ICMC-ASR challenge focuses on distributed microphones inside a vehicle~\cite{wang2024icmc}. Existing systems use seat zones to identify which occupant spoke~\cite{cerence2025assistant,sieve2020}, and in-car platforms now admit third-party conversational AI agents~\cite{apple2026carplay}. Earlier mobile systems used acoustic ranging through the car's speakers to tell whether the driver or a passenger is using a phone~\cite{yang2011driverphone}. 

\sysname differs from this work in three ways. First, it uses a single compact array rather than microphones distributed across the cabin, and unlike prior work~\cite{kothapally2022melsubband},  we study where to mount it. From the center of the ceiling, each seat lies in a distinct direction. From the dashboard, the driver and the passenger behind the driver lie at nearly the same angle, so the array must separate them by distance~\cite{patterson2022distance,chen2024soundbubbles}. Second, and more fundamentally, existing in-car systems determine where an occupant sits and what they said, and treat speech either as a command to the assistant or as audio to transcribe. None of them determines which occupants are talking to each other, and seat position alone cannot answer this: two neighbors may hold separate conversations while the driver talks to a passenger in the back. \sysname  adds the missing layer, the conversational structure of the cabin, so  an assistant can tell if it is being addressed, join one conversation, and leave the others undisturbed. Third, in-vehicle functions have traditionally run on dedicated electronic control units with tightly coupled, supplier-specific software~\cite{hietala2026sdv,liotou2026sdv}, a segmentation that software-defined vehicles aim to replace with centralized computing platforms; \sysname is a software layer for such platforms, adding the conversational orchestration that current in-car speech systems lack.

%% file: system-1.tex
\section{System Design}

We first describe  speaker separation  and then our conversation grouping mechanism.

%% file: separation-2.tex
\subsection{In-Cabin Speaker  Separation}\label{sec:sep}

Our goal is to separate each occupant's speech in real time with a single compact microphone array. This requires outputs organized by seat rather than in an arbitrary speaker order, so that the system knows where each voice comes from; causal separation with a latency of a few tens of milliseconds; and robustness in a real car, to driving noise and to occupants whose voices and postures vary.

Achieving this is challenging for two reasons. First, with the array on the dashboard, the driver and the passenger behind the driver differ by  12$^\circ$ in azimuth. Direction, the cue most array-based separation relies on, cannot tell the two rows apart, so a talker in one row leaks into the seat in the other. Second, the cabin is small and highly reflective, occupants sit close to the array, and how people speak, lean, and turn their heads varies across sessions. %

We design a seat-conditioned joint separation network (\S\ref{sec:sepnet}) that extracts the speech from each seat, described by its direction and row. It separates all five seats jointly, so that they compete for, rather than share, the energy in the recording, and a small detection head determines which seats are active. We train it on recordings made in the car and adapt it to real talkers and to speech  outside the car (\S\ref{sec:training}).

\subsubsection{Seat-conditioned joint separation network}\label{sec:sepnet}

Let $x_m(t)$, $m = 0,\ldots,3$, be the array signals, with $m = 0$ the reference microphone. With $\mathcal{A}$ the set of active seats (those whose occupant is speaking), $x_m(t) = \sum_{k\in\mathcal{A}} s_{k,m}(t) + n_m(t)$, where $s_{k,m}$ is the reverberant speech from seat $k$ at microphone $m$ and $n_m$ is the in-car noise. Queried with a seat's fixed azimuth $\theta_k$ and row $r_k$, the network $\mathcal{M}$ outputs $s_{k,0}(t)$, the occupant's speech at the reference microphone, or silence if the seat is inactive. One network with shared weights serves all five seats in parallel.

\noindent\textbf{Aligning to a seat.} Rather than input  azimuth, we steer the array toward the queried seat. Under a far-field assumption, the delay of microphone $m$ relative to the reference for a source at azimuth $\theta$, and the aligned spectrum, are
\begin{equation*}
\begin{gathered}
d_m(\theta)=\frac{(\mathbf{p}_0-\mathbf{p}_m)^{\top}\mathbf{u}(\theta)}{c}, 
\tilde{X}_m(t,f)=X_m(t,f)\,e^{\,j2\pi f\, d_m(\theta_k)}
\end{gathered}
\label{eq:align}
\end{equation*}
where $\mathbf{p}_m$ is the position of microphone $m$, $\mathbf{u}(\theta)$ the unit vector toward $\theta$, $c$ the speed of sound and $X_m(t,f)$ the short-time Fourier transform (STFT) of $x_m$. Because these delays span only a few samples, we apply them as fractional delays via phase rotation. This time-aligns the queried seat's sound across channels, and the network learns to keep it. Alongside the real and imaginary parts of the four aligned channels, we input each channel's level and phase differences relative to the reference, classic spatial cues that help the network learn the spatial structure of the input faster.

\noindent\textbf{Distinguishing the rows.} From the dashboard, alignment separates left seats from right seats, but not a seat from the one behind it. We therefore condition the network on the row $r_k$ using FiLM layers~\cite{perez2018film}, which scale and shift features per row, applied after the encoder and  every block. The  network then extracts a nearby front-row talker or a farther rear-row talker in the same direction, using distance cues~\cite{chen2024soundbubbles,naturecomms}.

\noindent\textbf{Separating the seats jointly.} Our backbone is a causal TF-GridNet implementation from~\cite{spatialtranslation}.  Extracted independently, seats often share the same speech: a talker leaks into the adjacent seat in the other row, and the rear-middle output picks up the talkers on both sides. We therefore let the five queries interact. After some of the blocks, the five embeddings at each time-frequency bin pass through `seat attention:' multi-head self-attention across seats and a feed-forward layer, both with pre-normalization and residual connections. Attention spans seats within a frame. Zero-initializing the output projections lets the joint model start from the single-seat model used to initialize it.

A sixth ``rest'' output, decoded from the average seat embedding, absorbs what belongs to no active seat: noise, reverberation tails and residual crosstalk. Finally, we enforce mixture consistency. With $\hat{s}_1, \ldots, \hat{s}_6$ the outputs and $\mathcal{F}$ the Fourier transform over non-overlapping one-frame blocks, the network predicts weights $w_i(t,f)$, softmax-normalized across outputs, and redistributes the residual as,
\begin{equation*}
\begin{gathered}
R=\mathcal{F}\Big(x_0-\sum_{i=1}^{6}\hat{s}_i\Big), 
\hat{s}_i\leftarrow\hat{s}_i+\mathcal{F}^{-1}\big(w_i\odot R\big), \sum_{i=1}^{6} w_i(t,f)=1
\end{gathered}
\label{eq:proj}
\end{equation*}

The outputs then sum exactly to the reference mixture, so the seats compete for its energy: energy taken by one output is unavailable to the others, and speech cannot be duplicated across seats. The projection adds no delay.

\noindent\textbf{Detecting active seats.} Output energy is an unreliable sign of activity, since a silent seat next to active ones can receive leaked energy. A small detection head thus predicts, for each frame, which seats are active. It averages each seat's last-block features over frequency, projects them, concatenates the five seats, and applies a causal GRU and a linear layer that output one logit per seat and frame. Seeing all seats at once, it can learn that energy in the rear-middle output is leakage when both rear side seats are active. A seat is active in a segment when the mean of its top 20\% (set heuristically)  frame probabilities exceeds a threshold chosen, for each array placement, on training mixtures. The head adds negligible computation and leaves the separated outputs unchanged.

\subsubsection{Training for real-world generalization}\label{sec:training}
To generalize to a real cabin and real occupants, we train as follows.

\noindent\textbf{Recording the cabin.} We place a loudspeaker at the headrest of each seat and play  speech from a public corpus, one seat at a time, for a total of {6} hours of recordings. We record each seat at several loudspeaker positions: upright, and leaning toward the window or the center. Some positions are held out for testing; at the other positions, we record separate training and validation passages from disjoint talkers. In-car noise is recorded separately and split in time into training and test portions. Every recording contains cabin background noise, which the network should not learn to reproduce, so we denoise each recording with a Wiener filter whose noise spectrum comes from a recording of the parked car with the power off. All four channels share one real-valued gain per time-frequency bin, preserving the inter-channel phase and level differences and hence the spatial cues. The denoised, still reverberant signal $\bar{s}_k$ at the reference microphone replaces $s_{k,0}$ as the training target.

\noindent\textbf{Synthesizing mixtures.} We generate mixtures on the fly by summing single-seat recordings, so their spatial cues are those of the real cabin. Each mixture has zero to five active seats with random gains. We oversample seats on the same side, the hardest case for the dashboard array, and with five occupants we place the rear side seats at window-side positions, as passengers do in practice. Summing raw recordings would accumulate their background noise, so we use the denoised versions of all but one randomly chosen source, following~\cite{acousticswarm},  which stays unprocessed to retain realistic ambient noise. Targets are always denoised, and we add in-car noise at a random signal-to-noise ratio.

\noindent\textbf{Loss function.} We train the network with
\begin{equation*}
\begin{aligned}\mathcal{L}&=\frac{1}{\sum_k\lambda_k}\sum_{k=1}^{5}\lambda_k\,\ell(\hat{s}_k,\bar{s}_k)+\alpha\,\ell\Big(\hat{s}_6,\ x_0-\sum_{k\in\mathcal{A}}\bar{s}_k\Big),\\
\ell(\hat{s},s)&=\begin{cases}-10\log_{10}\dfrac{\lVert s\rVert^2}{\lVert s-\hat{s}\rVert^2}, & s\ \text{active},\\[4pt]
\nu\,\lVert\hat{s}\rVert_1/T, & \text{otherwise}.\end{cases}\end{aligned}
\label{eq:loss}
\end{equation*}
For an active seat, the loss is the negative signal-to-noise ratio of the output; for a silent seat, it penalizes the output amplitude so that the network outputs silence. The weights $\lambda_k$ emphasize the driver, the primary user of an in-car assistant, and the rest output is trained toward the part of the mixture that belongs to no active seat. %

\noindent\textbf{Training stages.} We first train a single-seat model and use it to initialize the joint five-seat model. We then continue training with position augmentation to mimic occupants who lean or turn their heads: we re-delay each source per channel according to the array geometry, as if it came from a slightly different direction, and perturb the gains of the non-reference channels. We also perturb the query azimuth, since occupants do not sit exactly at their seat's nominal direction. Finally, we add the detection head and train it jointly with a binary cross-entropy loss on frame labels. A frame of an occupied seat is labeled active when its target's energy is within 30\,dB of the target's loudest frame, so pauses within speech count as silent. Training details are in~\xref{appendix:trainingdetails}.  %

\noindent\textbf{Fine-tuning with real talkers and outside speech.} A loudspeaker is not a person: a mouth radiates differently, and people lean and turn their heads while they talk. So, we  fine-tune with {0.4} hours of real speech. Two participants, absent from all tests, read aloud alone at every seat with both array placements. Since each recording has a single talker, we denoise and mix these recordings exactly like the loudspeaker recordings. A person speaking outside an open window can also be mistaken for an occupant. For each array placement, we recorded one participant speaking outside each of the four open  windows for seven minutes, and add this speech to 30\% of the fine-tuning mixtures at 0--20\,dB below the speech inside. Since this  is absent from every seat target, the network learns to assign it to the rest output.

%% file: implementation-1.tex
\subsubsection{Implementation details}\label{sec:impl}

We use a ReSpeaker XVF3800 array with four microphones on a 6.6\,cm square, using only its four raw channels sampled at 16\,kHz. We attach it with adhesive at the center of the dashboard of a Chevrolet Equinox EV, and also evaluate it at the center of the ceiling. From the dashboard, the driver and rear-left seats differ in azimuth by about 12$^\circ$. For the loudspeaker recordings, a Rokono BASS+ Mini Speaker plays LibriTTS speech at a normal speaking level. Each seat has about six training and two test-only positions with the dashboard array, and about four and one with the ceiling array. We recorded road noise while driving at normal speed on urban roads around campus, air conditioning at the medium fan setting, idle noise with the vehicle on and the air conditioning off, and podcasts, music and navigation prompts played through the car's speakers. Real talkers and outside speech were recorded in the parked car with the vehicle powered off.

In the separation network, the STFT uses a 40\,ms hop and a 7.5\,ms look-ahead. The backbone has six blocks with 32-dimensional embeddings and 64-unit LSTMs, with four-head seat attention after the second, fourth and sixth blocks. The detection head projects each seat's features to 32 dimensions and uses a 64-unit GRU, adding 0.045\,M parameters to a total of 0.72\,M. Its threshold, chosen to maximize exact-match accuracy on mixtures synthesized {from the training recordings}, is 0.65 for the dashboard array and 0.85 for the ceiling array.

%% file: conversation-1.tex
\subsection{Conversation grouping}
\label{sec:grouping}

Separation tells us who speaks and where, but not who is talking with whom. Position cannot answer this: people sitting side by side may hold separate conversations, while people far apart may share one. The number of conversations is also unknown and changes as people join, leave and move between them. Our  observation is that people in the same conversation coordinate both \emph{when} they speak and \emph{what} they say, while people in different conversations do neither.

\subsubsection{Joint timing and content grouping}
Prior conversation-aware hearing systems group speakers by timing alone~\cite{chen2024tce,hu2025proactive}. While timing is informative~\cite{sacks1974turntaking,stivers2009universals}, turns in unrelated conversations can line up by chance, and an answer is often recognizable only from the question it follows, which requires using content as well. In our design, Qwen3-ASR-1.7B transcribes each stream into utterances and Qwen3-ForcedAligner-0.6B~\cite{qwen2026qwen3asr} adds word-level start and end times. We merge the utterances of all streams into one sequence ordered by start time, one line per utterance in the form ``[$t_\mathrm{start}$--$t_\mathrm{end}$] \emph{stream}: \emph{words}'', with times at 0.1\,s resolution. This preserves the gaps, overlaps and order between turns, and the words preserve what each person says, so one small language model can weigh both cues together.

Specifically, we fine-tune a small decoder-only language model to answer, after the timed transcript, with one label per stream; streams with the same label form a conversation, and streams in no conversation receive \emph{none}. So that every grouping maps to exactly one answer, we number conversations in order of their lowest stream index; the model is thus never penalized for an equivalent relabeling. Since all streams are treated alike, no anchor speaker is needed: the model groups everyone at once and can output any number of conversations, including a conversation of one, such as a person on a phone call. We fine-tune all parameters with the negative log-likelihood loss, computed only on the answer tokens so that the model learns to group rather than continue the conversation.

\subsubsection{Tracking membership over time}
Conversations evolve as they happen, so we regroup the streams repeatedly. At each decision, the model reads the transcript so far and outputs the current grouping, revising earlier decisions as people join, leave or switch. We do not give the model the current time: the transcript already ends at the decision point, so the model can run at any interval. When the transcript exceeds the model's context, we drop its earliest lines, since recent turns matter most for the current grouping.

Training requires the correct grouping at every moment, but membership is not directly observable: people rarely announce that they join or leave a conversation, and listeners signal attention with backchannels such as ``mm-hm'' without taking a turn~\cite{sacks1974turntaking}. We therefore label membership by participation rather than presence, measuring utterance durations from word timestamps. A person joins a conversation after an utterance of at least 2\,s in it, which excludes almost all backchannels: fewer than 1\% of backchannels in CANDOR~\cite{reece2023candor} and Seamless~\cite{agrawal2025seamless} last 2\,s or longer. A person already in one conversation needs an utterance of at least 5\,s to move to another, so that a passing remark to another group is not a switch, or 2\,s to move into or out of a phone call. A person silent for 60\,s is assigned to no conversation. These thresholds are based on~\cite{hu2025proactive} and empirical heuristics. %

\begin{figure}[t]
  \centering
  \includegraphics[width=\columnwidth]{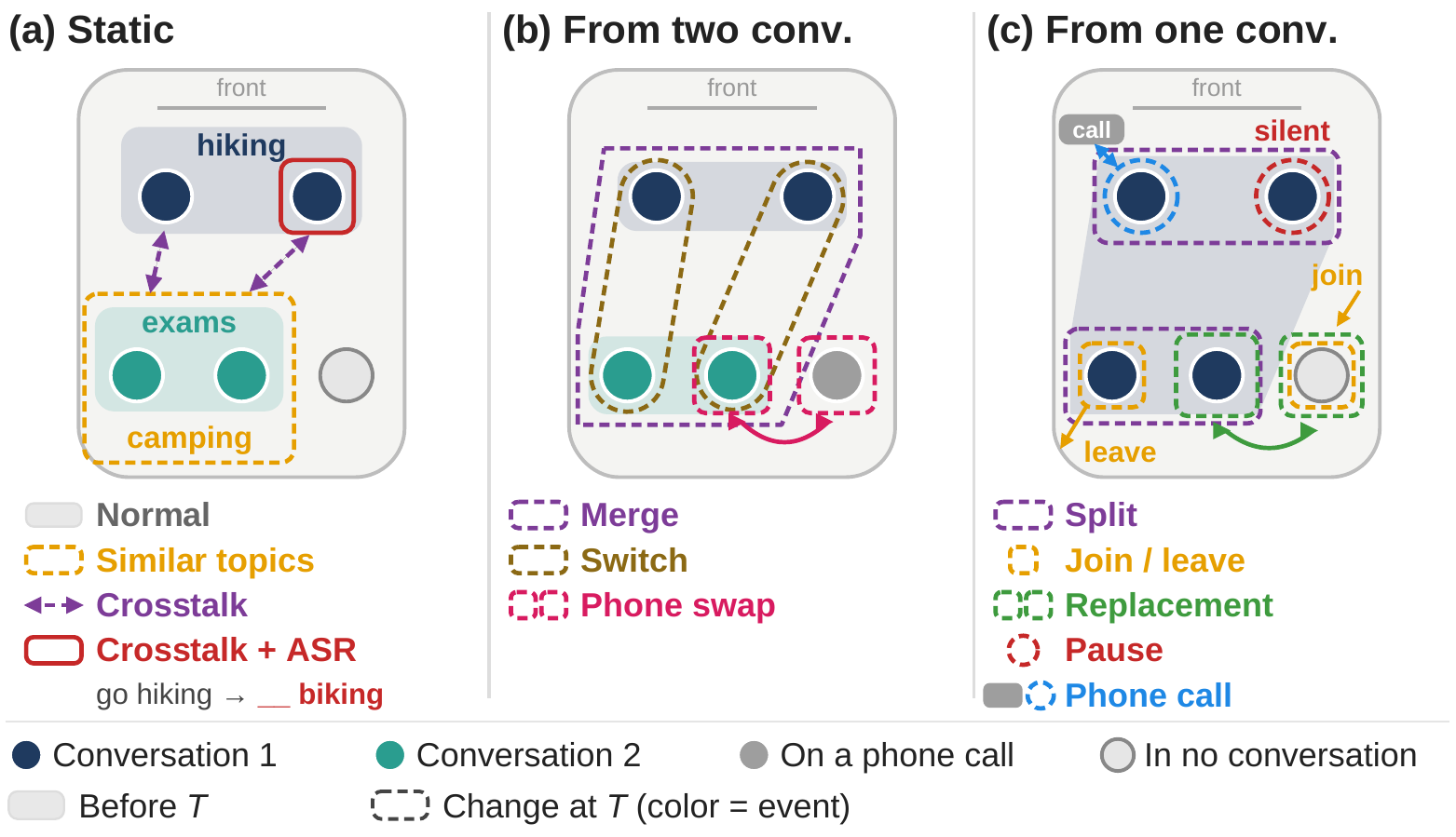}
  \vskip -0.15in
  \caption{Static and dynamic scenes. \textnormal{ (a) Static scenes under 4 conditions. (b) Dynamic events created from 2 conversations and (c) from one conversation. Dashed outlines mark the change at time $T$, with color indicating the event.}}
  \vskip -0.15in
  \label{fig:scenes}
\end{figure}

\subsubsection{Training for dynamic conversations}

Fine-tuning needs many concurrent conversations with per-person transcripts and the correct grouping at every moment, which do not exist at scale. We therefore compose them from multiple single-conversation corpora that record each participant on a separate channel, and transcribe each channel with the run-time recognizer so that the transcripts carry realistic errors and timing. 
Composing naively, however, creates shortcuts that the model would learn instead of the task: speech cut mid-sentence or pasted with unnatural gaps reveals where one source ends and another begins, conversations from different recordings differ in style, and conversations on unrelated topics can be separated by content alone. 

We avoid each shortcut. A scene keeps every conversation intact, with its natural turn-taking, and never deletes or inserts words. It draws its conversations from different sessions of the same corpus, so recording style does not reveal the grouping, and some scenes combine conversations on similar topics, so content alone is not enough. A scene may also include one side of a phone call, i.e., a conversation whose partner is not present.

\noindent\textbf{Dynamic events.} To follow changes, the model must see them in training, yet existing conversation corpora contain few people who leave one conversation for another. We create the events in Fig.~\ref{fig:scenes}b and c by rearranging real speech, without altering it:
\squishlist
\item \emph{Natural events.} \emph{Joins} and \emph{leaves} come from participants who start or stop talking partway through a session, and \emph{pauses} from participants who fall silent and later resume.
\item \emph{Phone calls.} We fill a natural silence of a participant with one side of a phone call.
\item \emph{Exchanges.} A \emph{switch} exchanges the continuations of two people in different conversations at the same moment, so each appears to move to the other's conversation. A \emph{phone swap} does the same for a person in a conversation and a person on a call, so one starts a call while the caller joins the conversation. In a \emph{replacement}, a person's speech after a given moment moves to an empty position, so one person leaves and another joins.
\item \emph{Merges and splits.} Two conversations end at an utterance boundary and their participants continue as one conversation, or one conversation ends and its participants continue as two. The new conversations begin at the start of an utterance, as naturally as a new topic would.
\squishend

\noindent\textbf{Corpora.} We compose scenes from AMI meetings with three to five participants~\cite{carletta2005ami}, two-person conversations from CANDOR~\cite{reece2023candor} and Seamless Interaction~\cite{agrawal2025seamless}, and one side of SpokenWOZ phone calls~\cite{si2023spokenwoz}, split by session into 60/20/20\% training, validation and test sets. Each scene has one to three conversations, and 40\% of scenes add a phone call whose remote side comes equally often from SpokenWOZ or another session of the same corpus. Similar topics are chosen with a Sentence-BERT encoder~\cite{reimers2019sbert}. The training set has 11,900 samples of 120--480\,s, yielding 91,041 training examples.

\noindent\textbf{Robustness to separated streams.} The corpora are recorded with close-talk microphones, whereas \sysname receives streams separated in a noisy environment. These contain residual speech from other people, recognition errors and speech broken into short pieces, and some people barely speak. A model fine-tuned only on clean transcripts would attribute leaked words to the wrong person, so we fine-tune on a mix of clean and degraded transcripts. In 20\% of static scenes, in which no one joins, leaves or switches, 10\% of the utterances also appear on another stream with a 20--300\,ms delay, imitating leakage from separation; another 20\% add the same leakage and delete or replace 10\% of the words, imitating recognition errors. We also split 30\% of the samples into fragments of one to eight words at pauses of at least 0.3\,s, and include people who speak only a few words.

\textbf{Training details.} We fine-tune all parameters for two epochs (20,606 steps) with AdamW ($\beta_1 = 0.9$, $\beta_2 = 0.95$, no weight decay), a peak learning rate of $2\times10^{-5}$ with 3\% linear warm-up and cosine decay, and gradient clipping at 1.0. Examples of similar length form micro-batches of at most 8,192 tokens, with two micro-batches per step (about 16k tokens). We keep \textsc{fp32} master weights, compute in \textsc{bfloat16} with gradient checkpointing, use the final checkpoint, and decode greedily. %

%% file: evaluation-3.tex
\section{Evaluation}
We evaluate speech separation (\S\ref{sec:eval_sep}), conversation grouping (\S\ref{sec:eval_group}),  end-to-end system (\S\ref{sec:eval_e2e}) and downstream task (\S\ref{sec:eval_downstream}).

\subsection{Speaker counting and separation}\label{sec:eval_sep}

\subsubsection{Metrics} We use four metrics.
\squishlist
\item \emph{Exact-match accuracy}: the fraction of mixtures in which all five seats are correctly classified as active or silent, i.e., both the number of talkers and their seats are correct.
\item \emph{Count accuracy}: the fraction of mixtures in which the number of seats declared active equals the number of talkers.
\item \emph{SI-SDRi}: the improvement in scale-invariant signal-to-distortion ratio of each active seat's output over the mixture.
\item \emph{Word error rate (WER)}: computed with Qwen3-ASR-1.7B, using  each talker's single-talker recording as the reference.
\squishend

\subsubsection{Real talkers in the car}\label{sec:real} {Nine} participants (two female, {seven} male, aged 20--30) took part in our recordings; those used for fine-tuning (\S\ref{sec:training}) are disjoint from those used for testing. To test each seat in isolation, each participant read a conversational script aloud alone at each of the five seats while moving their head, with the array on the dashboard and on the ceiling. Because the array's position and orientation were fixed across recordings, summing recordings from different seats yields mixtures of real talkers with exact seat labels. We generate 1,000 eight-second mixtures per placement, 200 for each number of talkers from one to five, with talker gains within $\pm3$\,dB and in-car noise added (\xref{sec:noise}).

\begin{table}[t!]
\centering
\footnotesize
\caption{Real talkers: count accuracy and exact-match accuracy (\%) by number of talkers.}
\label{tab:talkers}
\vskip -0.15in
\resizebox{\linewidth}{!}{%
\begin{tabular}{llcccccc}
\toprule
 & & \multicolumn{5}{c}{Number of talkers} & \\ \cmidrule(lr){3-7}
Array & Metric & 1 & 2 & 3 & 4 & 5 & All \\ \midrule
\multirow{2}{*}{Dashboard} & Count acc. & 97.0 & 96.5 & 96.0 & 98.5 & 97.0 & 97.0 \\
                           & Exact match & 96.5 & 96.5 & 95.5 & 98.5 & 97.0 & 96.8 \\ \midrule
\multirow{2}{*}{Ceiling}   & Count acc. & 98.0 & 94.0 & 97.0 & 92.0 & 94.5 & 95.1 \\
                           & Exact match & 98.0 & 94.0 & 97.0 & 92.0 & 94.5 & 95.1 \\
\bottomrule
\end{tabular}}
\vskip -0.1in
\end{table}

\begin{figure}[t]
  \centering
  \includegraphics[width=\columnwidth]{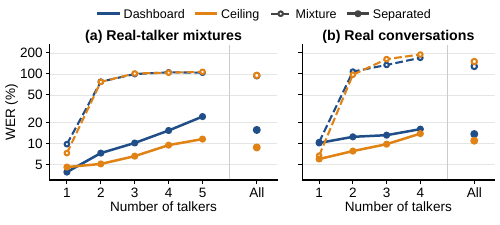}
  \vskip -0.15in
  \caption{\textnormal{{Word error rate (log scale) for (a) mixtures of real talkers,  (b) real concurrent in-car conversations. All: over all words of all talkers.}}}
  \vskip -0.1in
  \label{fig:wer}
\end{figure}

Table~\ref{tab:talkers} shows the results for both placements and each number of talkers. {The lower accuracy on the ceiling comes mostly from missed talkers: 45 of the 49 incorrect ceiling mixtures contain only misses, and 30 of the 56 missed seats have detection scores between 0.6 and 0.85, just below the ceiling threshold of 0.85 chosen on mixtures synthesized from the training recordings. On the dashboard, errors are split between missed seats (19) and false alarms (18).} To measure how separation helps downstream recognition, we transcribe each separated output, and the unseparated mixture at the reference microphone as a reference point, on 60 mixtures per number of talkers. With two or more talkers, the mixture is nearly unintelligible to the recognizer. Separation brings the WER to a usable level (Fig.~\ref{fig:wer}a).

\subsubsection{Robustness to in-car noise}\label{sec:noise}

To evaluate noise types and compare with existing methods (\xref{sec:baselines}), we build a large loudspeaker test set solely from test-only positions, which are never used for training, validation or threshold selection, and from unseen talkers. All methods are compared on the same 30,000 four-second mixtures, split equally among one to five talkers; the noise and outside-speech tests use 1,000 mixtures per condition, 200 per number of talkers. Reflecting typical occupancy, the rear-middle seat is occupied only when all five seats are. Every mixture includes in-car noise from the test portions of all noise recordings, at an SNR drawn uniformly from 0--20\,dB (see~\xref{sec:window} for outside speech). %

In-car noise varies widely. Road noise and air conditioning are broadband and steady, with road noise concentrated at low frequencies; idle noise, recorded with the vehicle on and the air conditioning off, contains the residual cabin background; and podcasts, music and navigation prompts are speech-like. So, we  evaluate each type separately by collecting data in different scenarios, including driving, in Table~\ref{tab:SNR}, adding its test portion to the test mixtures at 0--20\,dB SNR relative to mixture, so that the speech is identical across conditions and only  noise changes.

\begin{table}[t]
\centering
\footnotesize
\caption{\textnormal{Exact-match accuracy (\%) for each noise type.}}
\vskip -0,15in
\label{tab:SNR}
\setlength{\tabcolsep}{1.5pt}
\begin{tabular*}{\columnwidth}{@{\extracolsep{\fill}}lcccccccccc}
\toprule
 & \multicolumn{5}{c}{Dashboard, SNR (dB)} & \multicolumn{5}{c}{Ceiling, SNR (dB)} \\ \cmidrule(lr){2-6} \cmidrule(lr){7-11}
Noise & 0 & 5 & 10 & 15 & 20 & 0 & 5 & 10 & 15 & 20 \\ \midrule
Podcast    & 93.2 & 94.9 & 95.6 & 95.7 & 96.0 & 97.1 & 98.6 & 99.4 & 99.4 & 99.5 \\
Music      & 89.4 & 92.4 & 95.1 & 96.0 & 96.4 & 96.3 & 97.9 & 98.8 & 99.1 & 99.4 \\
Navigation & 95.8 & 97.4 & 97.8 & 97.2 & 97.0 & 98.1 & 98.5 & 99.1 & 99.4 & 99.5 \\
Road       & 96.4 & 98.0 & 97.8 & 97.7 & 97.2 & 98.0 & 98.7 & 99.2 & 99.5 & 99.6 \\
A/C        & 90.7 & 95.0 & 96.8 & 96.8 & 96.9 & 94.4 & 96.9 & 98.0 & 99.1 & 99.3 \\
Idle       & 90.6 & 96.1 & 97.3 & 97.7 & 97.4 & 91.6 & 96.8 & 98.6 & 99.2 & 99.3 \\
\bottomrule
\end{tabular*}
\vskip -0.1in
\end{table}

\begin{table}[t]
\centering
\footnotesize
\caption{\textnormal{Comparison with existing methods, with noise. $^{*}$At its threshold, MVDR declares almost every seat active, which is correct only when all five seats are occupied.}}
\vskip -0.15in
\label{tab:methods}
\setlength{\tabcolsep}{1.5pt}
\begin{tabular*}{\columnwidth}{@{\extracolsep{\fill}}lcccccccc}
\toprule
\multirow{2}{*}{Method}
  & \multicolumn{5}{c}{Exact match by \# talkers}
  & \multirow{2}{*}{Mean}
  & \multirow{2}{*}{\shortstack{SI-SDRi\\(dB)}}
  & \multirow{2}{*}{\shortstack{Params\\(M)}} \\ \cmidrule(lr){2-6}
  & 1 & 2 & 3 & 4 & 5 & & & \\ \midrule
\multicolumn{9}{l}{\textit{Dashboard}} \\
MVDR          & 52.1 & 51.4 & 37.1 & 20.1 & 76.8$^{*}$ & 47.5 & $-1.2$ & --- \\
FaSNet-TAC    & 83.6 & 43.5 & 31.8 & 15.6 & 10.3 & 37.0 & 3.1 & 0.995 \\
SpatialNet    & 86.6 & 62.0 & 49.1 & 39.6 & 33.6 & 54.2 & 12.2 & 1.586 \\
DSENet        & 85.3 & 91.7 & 80.7 & 92.9 & 98.0 & 89.7 & 15.4 & 2.845 \\
\textbf{Ours} & 99.6 & 99.0 & 94.4 & 93.8 & 94.6 & \textbf{96.3} & 14.3 & 0.72 \\ \midrule
\multicolumn{9}{l}{\textit{Ceiling}} \\
MVDR          & 62.3 & 53.2 & 44.2 & 16.5 & 63.4$^{*}$ & 47.9 & 4.9 & --- \\
FaSNet-TAC    & 98.9 & 97.8 & 90.7 & 81.1 & 25.8 & 78.8 & 10.9 & 0.995 \\
SpatialNet    & 99.1 & 99.6 & 98.8 & 98.3 & 54.8 & 90.1 & 19.1 & 1.586 \\
DSENet        & 98.2 & 96.7 & 97.5 & 99.7 & 97.2 & 97.9 & 19.1 & 2.845 \\
\textbf{Ours} & 99.9 & 99.7 & 98.8 & 99.8 & 96.6 & \textbf{99.0} & 18.5 & 0.72 \\
\bottomrule
\end{tabular*}
\vskip -0.1in
\end{table}

\subsubsection{Comparison with existing methods}\label{sec:baselines}

We compare with three classes of streaming methods, all evaluated on the same mixtures. (1) \emph{Beamforming.} We steer an MVDR beamformer to each seat. To favor it, we use the ground-truth interference covariance, which a deployed system cannot obtain, and choose its detection threshold on the test set; it thus represents an upper bound for beamforming. (2) \emph{Blind separation with localization.} Causal FaSNet-TAC and online SpatialNet separate the mixture into a fixed number of streams without knowing where the talkers are; we assign each stream to a seat using SRP-PHAT localization. (3) \emph{Direction-conditioned extraction.} Online DSENet extracts the talker from a given direction. We query it with the same seat azimuths as our network, using its official configuration. Unlike our network, it has no notion of rows and extracts each seat independently.  {{We use the official open-source code of each baseline network.}} We train all learned baselines on the same  data as our network.  For  baselines, a seat is active when its output energy relative to the mixture exceeds a threshold, chosen on the same training mixtures we use to set our detection threshold.

Table~\ref{tab:methods} shows that our network achieves the highest mean exact-match accuracy with both arrays while being the smallest learned model. The gap is largest with the dashboard array, where seats on the same side share a direction. Blind separation degrades quickly as talkers are added: SpatialNet separates the talkers well, but localization cannot tell which row a stream comes from, so streams are assigned to the wrong seat or to none, and FaSNet-TAC also separates less well. The beamformer fails because, even with oracle interference statistics, a compact array cannot form a beam narrow enough to separate two seats in nearly the same direction. DSENet is the strongest baseline: our network outperforms it for one to four talkers, while DSENet is higher with five, and with the ceiling array our network still halves its errors.

DSENet has four times as many parameters as our network and achieves about 1\,dB higher SI-SDRi, but lower seat accuracy {when its active seats are declared by energy thresholding (ablations in \S\ref{sec:ablation})}. SpatialNet, with twice our parameters, matches DSENet's  quality on the ceiling, yet still assigns some streams to the wrong seat or to none.

\begin{figure}[t]
\centering
\includegraphics[width=0.76\linewidth]{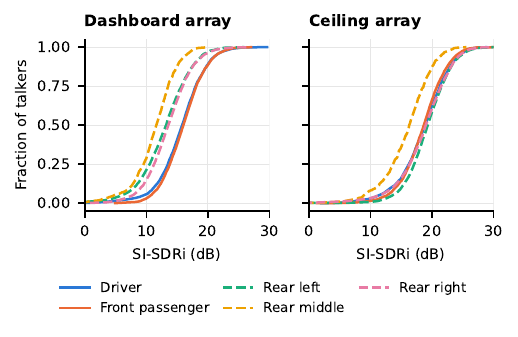}
\vskip -0.18in
\caption{\textnormal{Cumulative distribution of SI-SDRi for each seat, with the array on the dashboard and on the ceiling (with noise). Solid: front row; dashed: rear row.}}
\vskip -0.1in
\label{fig:cdf_seats}
\end{figure}

\subsubsection{Separation quality per seat}\label{sec:perseat}

Separation quality varies by seat, since seats lie at different distances and directions from the array. With the dashboard array, the front seats average 15.6 and 16.0\,dB SI-SDRi, about 2.5\,dB more than the rear side seats (12.9 and 13.5\,dB), whose talkers are farther away and more reverberant; the rear-middle seat, occupied only when all five seats are, is lowest at 11.3\,dB. The ceiling array is at a more similar distance from all seats: the four outer seats range from 18.5 to 19.2\,dB, and the rear-middle seat is again lowest at 15.9\,dB. These gaps hold across the full distributions (Fig.~\ref{fig:cdf_seats}): with the dashboard array, the rear-seat curves lie 2--3\,dB to the left of the front-seat curves over their whole range, while with the ceiling array, the curves nearly coincide except for the rear-middle seat.

\begin{figure*}[t]
  \centering
  \includegraphics[width=\textwidth]{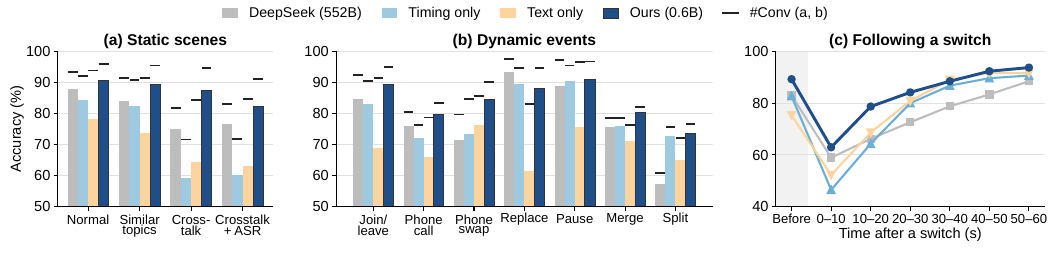}
  \vskip -0.15in
  \caption{\textnormal{{Grouping accuracy on composed conversations: (a) static scenes; (b) dynamic events; (c) people who switch conversations. Bars and lines: All; black ticks: \#Conv.}}}
  \label{fig:grouping}
  \vskip -0.1in
\end{figure*}

\subsection{Conversation grouping results}\label{sec:eval_group}

\subsubsection{Evaluation setup.} 
All test samples last 150\,s and come from the test split of each corpus, whose conversations never appear in fine-tuning. \emph{Static scenes} have four conditions of 300 samples each, 100 per corpus, and each condition adds one difficulty to the previous one (Fig.~\ref{fig:scenes}a): \emph{normal}; \emph{similar topics}; \emph{crosstalk}, in which 10\% of the utterances also appear on another stream with a 20--300\,ms delay; and \emph{crosstalk + ASR errors}, which also deletes or replaces 10\% of the words. \emph{Dynamic scenes} cover seven event types with up to 300 samples each, {plus 300 switches}, with every event occurring between 40 and 90\,s (Fig.~\ref{fig:scenes}b, c). We make a grouping decision every 10\,s from 10 to 150\,s, yielding about 4,500 decisions per static condition and per event type.

\noindent{\bf Metrics.} We report three accuracies: whether the number of conversations is correct (\emph{\#Conv}); the fraction of ground-truth conversations whose members are recovered exactly (\emph{Per-conv}); and whether every conversation is correct, including which streams are \emph{none} (\emph{All}). Appendix {\xref{app:perconv} reports  Per-conv.}

\noindent\textbf{Baselines.} We compare with two ablations of our input and one large model. \emph{Timing only} sees the same transcript without words, keeping each utterance's time span and stream; this corresponds to grouping by turn-taking, as in prior conversation-aware hearing systems~\cite{chen2024tce,hu2025proactive}. \emph{Text only} sees each stream's words joined into one line, without timing or interleaving. Both use our model, fine-tuning data and procedure, and differ only in the input. Finally, we prompt DeepSeek-V4.1-Flash~\cite{deepseek2026v4,deepseek2026v41flash}, without fine-tuning, with our timed transcript and labeling rules (\S\ref{sec:grouping}), with thinking enabled. It is one of the stronger open-weight large language models: a mixture-of-experts model with 552B parameters; in comparison our model has only 0.6B parameters. This is expected because specialized fine-tuned small models can outperform {general-purpose} frontier models on specific tasks~\cite{mobileaifactory}.

\subsubsection{Evaluating static scenes}
\label{sec:eval_static}

\begin{table}[t]
  \centering
  \footnotesize
  \caption{\textnormal{Grouping accuracy (\%) on static scenes by corpus and scene structure. A structure lists the conversation sizes, and ``p'' marks a one-sided phone call; e.g., 2+2+1p is two two-person conversations and a person on a phone call.}}
\vskip -0.15in
  \label{tab:grouping_structure}
  \setlength{\tabcolsep}{1.5pt}
  \begin{tabular*}{\columnwidth}{@{\extracolsep{\fill}}lcccccccc}
    \toprule
    & \multicolumn{2}{c}{DeepSeek (552B)} & \multicolumn{2}{c}{Timing only} & \multicolumn{2}{c}{Text only} & \multicolumn{2}{c}{Ours (0.6B)} \\
    \cmidrule(lr){2-3} \cmidrule(lr){4-5} \cmidrule(lr){6-7} \cmidrule(lr){8-9}
    Structure & \#Conv & All & \#Conv & All & \#Conv & All & \#Conv & All \\
    \midrule
    \multicolumn{9}{l}{\textit{AMI}} \\
    4      & 89.8 & 81.8 & 79.4 & 73.0 & 87.9 & 67.1 & \textbf{91.9} & \textbf{85.7} \\
    4+1p   & 81.7 & 72.7 & 77.8 & 62.2 & 84.4 & 61.4 & \textbf{91.3} & \textbf{82.7} \\
    3+2    & 73.6 & 61.9 & 84.6 & 67.9 & 82.2 & 53.2 & \textbf{94.3} & \textbf{77.0} \\
    3+1p   & 88.7 & 74.4 & 72.8 & 54.9 & 75.9 & 56.4 & \textbf{95.4} & \textbf{77.4} \\
    3      & 93.3 & 92.2 & 75.6 & 71.7 & 84.4 & 78.3 & \textbf{96.7} & \textbf{95.0} \\
    \midrule
    \multicolumn{9}{l}{\textit{CANDOR}} \\
    2+2    & 89.1 & 82.4 & 92.0 & 85.5 & 95.1 & 79.8 & \textbf{97.0} & \textbf{91.7} \\
    2+2+1p & 85.7 & 79.2 & 91.2 & 77.9 & 91.0 & 72.4 & \textbf{93.7} & \textbf{87.0} \\
    2      & 88.7 & 87.2 & 66.0 & 63.7 & 86.4 & 82.1 & \textbf{97.0} & \textbf{96.5} \\
    2+1p   & 89.2 & 86.8 & 72.4 & 69.2 & 88.6 & 79.1 & \textbf{93.7} & \textbf{90.5} \\
    \midrule
    \multicolumn{9}{l}{\textit{Seamless}} \\
    2+2    & 89.2 & 83.3 & 83.1 & 73.8 & 89.7 & 69.3 & \textbf{97.3} & \textbf{90.4} \\
    2+2+1p & 86.3 & 80.7 & 76.8 & 57.3 & 85.0 & 60.2 & \textbf{92.2} & \textbf{83.2} \\
    2      & 94.7 & 93.7 & 71.2 & 69.5 & 90.7 & 80.8 & \textbf{95.6} & \textbf{93.8} \\
    2+1p   & 87.7 & 83.7 & 66.2 & 59.3 & 87.4 & 79.0 & \textbf{94.8} & \textbf{87.2} \\
    \bottomrule
  \end{tabular*}
  \vskip -0.15in
\end{table}

{Fig.~\ref{fig:grouping}a} shows that on normal scenes and similar topics, our model outperforms timing only and, by a wider margin, text only. Similar topics hurt text only the most, since it relies on content alone, while our model loses little because timing still separates the conversations. Crosstalk exposes the weakness of each single cue: timing only cannot tell leaked words, which carry the timing of another person's turns, from the person's own speech, and text only cannot tell that a leaked word is a delayed copy of words spoken on another stream. Our model sees both the repeated words and their short delay, and remains accurate under crosstalk and recognition errors. DeepSeek is close to our model on normal scenes and similar topics, but under crosstalk, it falls well below our model. Before fine-tuning, Qwen3-0.6B-Base and Qwen3-0.6B return a parsable answer for only 2--3\%  and 12--20\%  of the decisions, the latter mostly by copying the example in the prompt, and gets every conversation right in at most 0.2\% of them.

Table~\ref{tab:grouping_structure} breaks the results down by corpus and scene structure. Our model is  accurate in every structure. Timing only has the most trouble counting conversations when a scene has a single conversation, with or without a phone call, since it often fails to recognize that people are talking at all: for two-person conversations in CANDOR and Seamless, it labels both people as \emph{none} in 28.9\% of the decisions, compared with 1.5\% for our model. Without words, a short reply is hard to tell from a backchannel, which by our labeling rule does not make a person a member. Adding a phone call lowers all accuracies, but ours the least in all three corpora. The hardest structure for our model is AMI 3+2 (77.0\%), likely because most AMI meetings follow the same design scenario, so content gives little help in separating the two conversations. %

\subsubsection{Evaluating dynamic events}
\label{sec:eval_dynamic}

We evaluate seven event types: joins and leaves, phone calls, phone swaps, replacements, pauses, merges and splits. For events with a duration, such as a pause or a phone call, both the start and the end change the grouping. {Fig.~\ref{fig:grouping}b} shows the results. Our model outperforms timing only most when the change must be recognized from what people say: {phone swaps, phone calls, joins and leaves, and merges}. On pauses, splits and replacements, which are defined by when people stop and start speaking, the two are {close}, with timing only slightly ahead on replacements. {Text only is less} accurate on every event except phone swaps, where the words of a call likely reveal it, and falls furthest behind on replacements, joins and pauses, since whether a person has joined, left or been silent for long can only be told from timing. DeepSeek is the most accurate on replacements and {close to our model on pauses}, but falls behind on phone swaps and splits. %

{Fig.~\ref{fig:grouping}c} shows how quickly each method follows a person who switches conversations. Our model leads most {in the first 20\,s after the switch}. At that point, the person has taken only one or two turns in the new conversation, so their timing still fits the old one, while their words already refer to the new topic. The gap narrows as the person takes more turns.  Error analysis is in Appendix~\xref{sec:dynamicerroranalysis}. %

\subsection{End-to-end system}\label{sec:eval_e2e}

\textbf{Data collection.} To evaluate the full system under real conditions, six participants held natural conversations in the car across sessions, with no restriction on topic or content. To keep the grouping ground truth accurate, we specified in advance only who would talk with whom in each segment, e.g., the whole car together, two separate conversations, a phone call, a merge, a split or a switch. The dashboard and ceiling arrays were recorded in separate sessions, about 2.5\,h of audio in total. Each participant held their own phone close to their mouth as a reference for their speech. We transcribed the phone recordings and verified speakers and words by listening, segment by segment; since each phone also picks up other talkers and cabin noise, a few errors may remain. After each segment, we noted the approximate time of every grouping change, then determined the exact time from the phone transcripts and verified it manually.

\noindent\textbf{Processing and metrics.} Our separation  processes a recording in streaming mode, and its detection head selects the active seats, whose outputs are transcribed with timestamps by the recognizer of \S\ref{sec:grouping}. The grouping model decides every 10\,s from the preceding 150\,s of transcript. WER, the grouping ground truth and the metrics follow \S\ref{sec:eval_sep} and \S\ref{sec:eval_group}.

\noindent\textbf{Results.} Fig.~\ref{fig:wer}b shows that with a single talker, separation barely changes the WER, since there is no interference to remove. With two or more talkers, recognizing the mixture also transcribes the other talkers, and separation reduces the WER from above 90\% to 7.8--16.1\%. With the dashboard array, rear seats have a higher WER than front seats, since they are farther from the array and share directions with the seats in front of them (\S\ref{sec:sep}); {the ceiling array}, at the center of the cabin, gives similar WER across rows.

Table~\ref{tab:e2e_grouping} reports grouping accuracy on the real recordings.  Accuracy is highest for static conversations, where the grouping stays consistent. In dynamic situations, errors concentrate shortly after a change.  Accuracy is low at the first two decisions because most of the 150\,s transcript that the model reads at that point still precedes the change, and the model needs a few turns under the new grouping before it confirms that a change has occurred. For merges, splits and switches, most errors occur at these two decisions, where the model typically follows the ground truth one or a few decisions late. {Joins and leaves are most affected by participants who speak little, for two reasons: separation may miss their few short utterances or attribute to them speech that leaks in from other seats, and even when their speech is transcribed correctly, a few short words give little content to tell which conversation they have joined.} Among phone calls, the hardest case is the phone swap, where two participants call one after the other: only one side of each call is audible in the car, and the model sometimes places the two callers in the same conversation. 

\begin{figure}[t]
  \centering
  \begin{subfigure}[b]{0.49\columnwidth}
    \centering
    \includegraphics[width=\linewidth]{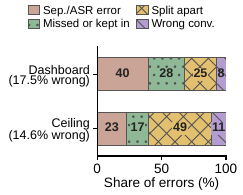}
    \caption{Error causes}
    \label{fig:e2e_errors}
  \end{subfigure}\hfill
  \begin{subfigure}[b]{0.49\columnwidth}
    \centering
    \includegraphics[width=\linewidth]{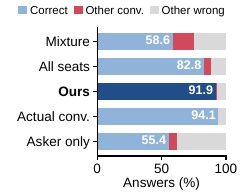}
    \caption{Question answering}
    \label{fig:qa}
  \end{subfigure}
  \vskip -0.15in
  \caption{\textnormal{(a) Causes of wrong grouping decisions on real in-car conversations, as a share of the wrong decisions. (b) Answers to questions about the asker's own conversation; red: the answer came from the other conversation.}}
  \vskip -0.1in
  \label{fig:e2e_downstream}
\end{figure}

{Fig.~\ref{fig:e2e_errors} breaks down the wrong decisions. Separation or recognition errors, i.e., decisions that are right when the grouping model reads the verified reference transcript, are more common on the dashboard. The rest come from the grouping model, which misses a participant or keeps one who has stopped talking (mostly misses), splits one conversation in two, or places a participant in the wrong conversation. Most of these grouping errors occur within 20\,s of a change (72\% on the dashboard and 67\% on the ceiling), and on the dashboard about half (47\%) involve a participant who has spoken for less than 5\,s in the preceding 150\,s.}

\begin{table}[t]
  \centering
  \footnotesize
  \caption{\textnormal{Grouping accuracy (\%) on real in-car conversations, with a decision each  10\,s on the transcript of prior 150\,s. }}
  \vskip -0.1in
  \label{tab:e2e_grouping}
  \setlength{\tabcolsep}{1.5pt}
  \begin{tabular*}{\columnwidth}{@{\extracolsep{\fill}}lcccccc}
    \toprule
    & \multicolumn{3}{c}{Dashboard} & \multicolumn{3}{c}{Ceiling} \\
    \cmidrule(lr){2-4} \cmidrule(lr){5-7}
    & \#Conv & Per-conv & All & \#Conv & Per-conv & All \\
    \midrule
    \multicolumn{7}{l}{{\textit{By situation}}} \\
    Static                      & 92.4 & 93.3 & 87.1 & 93.8 & 96.6 & 93.8 \\
    Join/leave, pause, replace  & 85.4 & 80.4 & 78.0 & 90.0 & 84.2 & 81.4 \\
    Phone call, phone swap      & 88.3 & 83.5 & 78.6 & 93.3 & 87.8 & 83.3 \\
    Merge, split, switch        & 96.3 & 84.9 & 81.5 & 85.3 & 87.8 & 82.7 \\
    \cmidrule(lr){1-7}
   {All situations} & 90.4 & 87.8 & 82.5 & 90.0 & 89.9 & 85.4 \\
    \midrule
    \multicolumn{7}{l}{{\textit{After a change, by time since the change}}} \\
    {0--10\,s}       & {82.3} & {72.3} & {62.9} & {82.5} &{74.7} & {70.2} \\
   {10--20\,s}      & {80.0} & {78.6} & {74.3} & {88.6} & {80.4} & {80.0} \\
   {20\,s or later} & {93.9} & {91.9} & {88.4} & {89.2} & {93.5} & {88.2} \\
    \bottomrule
  \end{tabular*}
  \vskip -0.1in
\end{table}

\subsubsection{Runtime analysis}\label{sec:eval_runtime}
We measure runtime on a OnePlus~15 phone (Snapdragon~8 Elite Gen~5: eight-core Oryon CPU, Adreno~840 GPU) and, since many cars have GPUs, on RTX~6000 and A40 GPUs. We report  real-time factor (RTF),  processing time divided by  input duration;  $RTF<1$ is real time~\cite{waveformer}. %

\begin{table}[t]
\centering
\footnotesize
\caption{\textnormal{RTF of the separation methods of Table~\ref{tab:methods} for all five seats. $^\dagger$Without SRP-PHAT seat assignment.}}
\vskip -0.15in
\label{tab:runtime_sep}
\setlength{\tabcolsep}{1.5pt}
\begin{tabular*}{\columnwidth}{@{\extracolsep{\fill}}lccccc}
\toprule
 & & \multicolumn{2}{c}{Phone CPU} & \multicolumn{2}{c}{Server GPU} \\ \cmidrule(lr){3-4} \cmidrule(lr){5-6}
Method & Params & 1 core & 4 cores & RTX~6000 & A40 \\ \midrule
FaSNet-TAC + SRP$^\dagger$ & 0.995M & 0.21 & 0.12 & 0.011 & 0.011 \\
SpatialNet + SRP$^\dagger$ & 1.586M & 1.43 & 0.87 & 0.027 & 0.024 \\
DSENet & 2.845M & 13.99 & 10.70 & 0.236 & 0.197 \\
\textbf{Ours} & 0.72M & \textbf{0.61} & 0.40 & 0.035 & 0.024 \\
\bottomrule
\end{tabular*}
\vskip -0.15in
\end{table}

\noindent\textbf{Separation methods.} Table~\ref{tab:runtime_sep} compares the separation methods on 2\,s of audio, in FP32 (ONNX Runtime on the phone, PyTorch on the GPUs). Our network is the only accurate method that runs in real time on one phone core. DSENet does not keep up even on four cores, since it runs its entire network for every seat query and needs about ten times our computation (212 vs.\ 20\,GMACs per second of audio). SpatialNet needs four cores even before seat assignment, and FaSNet-TAC is fast but  less accurate (Table~\ref{tab:methods}). MVDR is not listed, as it relies on  ground-truth interference covariance. %

\begin{table}[t]
\centering
\footnotesize
\caption{\textnormal{Mean and 95th-percentile RTF of each module. }}
\vskip -0.15in
\label{tab:runtime_sys}
\setlength{\tabcolsep}{1.3pt}
\setlength{\tabcolsep}{1.3pt}
\begin{tabular*}{\columnwidth}{@{\extracolsep{\fill}}lccccc}
\toprule
 & Cores & \multicolumn{2}{c}{Phone RTF} & \multicolumn{2}{c}{Server GPU} \\ \cmidrule(lr){3-4} \cmidrule(lr){5-6}
Module & (comp.\,+\,GPU) & CPU & GPU & RTX~6000 & A40 \\ \midrule
Separation & 1\,+\,0 & 0.74 {(0.74)} & -- & 0.33 {(0.35)} & {0.36 (0.37)} \\
ASR & 4\,+\,1 & {0.33 (0.37)} & {0.17 (0.21)} & {0.06 (0.10)} & 0.06 {(0.09)}  \\
Grouping & 0\,+\,1 & -- & {0.13 (0.25)} & 0.06 {(0.06)}  & 0.06 {(0.06)} \\
\bottomrule
\end{tabular*}
\vskip -0.1in
\end{table}

\noindent\textbf{Full system.} Table~\ref{tab:runtime_sys} shows each module of our system as deployed on the phone. Although the RTFs add up to more than 1, the modules run in parallel on different cores, and each keeps up with the audio on its own. Separation streams 40\,ms blocks on one dedicated core. ASR runs as two instances, one on the GPU and one on four CPU cores, and each separated utterance goes to the instance expected to finish first. Grouping runs on the GPU and takes about {1.3}\,s per decision. One core drives each GPU module, and one core is free. ASR and grouping use 8-bit weights on the phone and 16-bit weights on the GPUs. Running continuously on a 5-min 4-person recording, each grouping decision is ready on average 8.6\,s after its 10\,s interval ends, before the next interval ends, so the system keeps up with the conversation. %

\subsection{Downstream  Q\&A    task}\label{sec:eval_downstream}

Conversation channels let an agent read only the conversation a passenger is part of. To test this, a passenger asks a multiple-choice question about their own conversation, answered by another participant of it, while a second conversation takes place in the cabin. One of the four options comes from the other conversation,  so choosing it means the agent mixed up the two conversations. Qwen3-8B answers each of 186 questions (\xref{app:qa}) from the preceding 150\,s, given one of five transcripts (Fig.~\ref{fig:qa}): one unseparated microphone without speaker labels (\emph{Mixture}); all separated seats; the seats our system places in the asker's conversation (\emph{Ours}); the seats in the actual conversation; or the asker's speech alone. Separating the seats and then restricting the agent to the predicted conversation each improve accuracy, while answers from the other conversation drop from 16.7\% to 1.1\%. Accuracy from the asker's speech alone is close to that of the mixture. %

%% file: discuss-1.tex
\section{Limitations and Discussion}
\label{sec:discussion}

 Larger vehicles such as vans and shuttles, and larger gatherings, can include more speakers and more concurrent conversations.  Cabins also differ in size, seat layout, and where an array can be mounted.  Our separation network is trained on recordings with a few hours of loudspeaker speech played at several positions per seat, in-car noise, and a small amount of  speech from a few  humans, which bounds the cost. %

 We also do not evaluate people who change seats during a conversation. In a car this is neither common nor practical. 
 \sysname needs tens of seconds of context to recognize that a person has moved from one conversation to another, since the language model must observe some turns before it can tell who is now responding to whom. As a result, a brief remark to another group, such as a single question to the driver, may not change the assignment. %

A passenger who only listens belongs to no channel, and one who says mostly backchannels, e.g.,  ``mm-hm'' or ``yeah'', offers few words  to place them in a conversation. Conversation membership is also not always clear-cut. Someone may half-listen to two conversations, or make a passing comment to another group without leaving their own. Supporting partial or overlapping membership is future work.
 
Conversation membership changes over tens of seconds rather than milliseconds. Before a grouping decision is available, an agent that needs to respond can be given all separated streams at once.
 Hearing aids and earbuds play audio back to the listener and require end-to-end latencies below about 20~ms~\cite{oh2026aurchestra,naturecomms}. Applying \sysname to them would require lower-latency separation~\cite{tfmlpnet,naturecomms}. The slower grouping could remain, but after a switch the listener would briefly hear the wrong conversation before the system updates.
 
{\sysname transcribes everyone in a space, similar to what is done on Apple Watch~\cite{apple}. Running on the device keeps audio and transcripts local, but deployments should also make the system visible to everyone present. } Finally, turn-taking norms vary across languages and cultures~\cite{stivers2009universals}, so evaluating  across languages is an important next step.

 \section{Conclusion}
We present \sysname, the first system that separates every conversation in a shared acoustic space into its own stream using audio alone. We  combine single-array speaker separation with a small on-device language model that reasons over when people speak and what they say. By letting AI agents tune into the conversation that matters, we take an important step toward agents that follow the conversations around them rather than only respond to commands.

%% file: appendix-1.tex
\section{Training details}\label{appendix:trainingdetails}

For training, the Wiener gain is floored at $-25$\,dB. Training mixtures are 4\,s; 5\% contain no occupant, source gains vary within $\pm10$\,dB, and 80\% include noise at 0--20\,dB SNR.  $\lambda = 2$ for the driver and 1 for the other seats, $\alpha = 0.5$ and $\nu = 100$, and a target is active when its energy is within 40\,dB of the mixture. Position augmentation perturbs source directions within $\pm4^\circ$ and channel gains within $\pm1$\,dB, and the query azimuth within $\pm5^\circ$ (dashboard) or $\pm10^\circ$ (ceiling). We use Adam with gradient clipping at 1.0, four mixtures (20 seat queries) per step, four-step gradient accumulation and 1,000 steps per epoch. The learning rate is $10^{-4}$ for the joint model and $5\times10^{-5}$ for the position-augmentation and detection stages; layers new at a stage use $5\times10^{-4}$, namely the seat-attention layers, rest decoder and projection weights in the joint model, and the detection head in the last stage. We halve the learning rate when the validation loss plateaus and stop early. The detection loss is weighted equally with the separation loss, with frames where the driver seat is empty weighted five times. For fine-tuning with real talkers and outside speech, we update all layers at $2\times10^{-5}$ for 15 epochs and keep the epoch with the lowest validation loss. Training runs on a single NVIDIA L40S GPU.

\section{Speech from outside the car}\label{sec:window}

When a window is open, a person speaking outside may be mistaken for the occupant next to that window, adding a phantom talker to the conversation. To evaluate this, for each array placement, we add the held-out 20\% of the outside recordings (\S\ref{sec:training}) to 1,000 loudspeaker test mixtures, 200 per number of talkers, with each window used for a quarter of them. We add the outside speech at the level measured in the car, about 6--13\,dB below the speech inside, and, as a stress test, at 20 and 10\,dB below and equal to it. We report the false-alarm rate on silent seats (the fraction declared active), in particular for the seat next to the open window; exact-match and count accuracy; and the change in SI-SDRi relative to the same mixtures without outside speech.

\begin{table}[t]
\centering
\footnotesize
\caption{\textnormal{Speech from outside the car, at the level measured in the car and, as a stress test, at 20\,dB and 10\,dB below and equal to the speech inside. False-alarm (FA) rates (\%) for empty seats and for the seat next to the open window, exact-match and count accuracy (\%), and change in SI-SDRi (dB) relative to the same mixtures without outside speech.}}
\vskip -0.15in
\label{tab:window}
\setlength{\tabcolsep}{2pt}
\begin{tabular*}{\columnwidth}{@{\extracolsep{\fill}}llccccc}
\toprule
Array & Level & \makecell{Empty-\\seat FA} & \makecell{Window-\\seat FA} & Exact & Count & \makecell{$\Delta$SI-\\SDRi} \\ \midrule
\multirow{4}{*}{Dashboard}
  & measured  & 3.3 & 8.9  & 90.2 & 90.3 & $-1.1$ \\
  & $-$20\,dB & 1.7 & 3.5  & 95.4 & 95.4 & $-0.3$ \\
  & $-$10\,dB & 3.3 & 8.5  & 91.2 & 91.3 & $-1.0$ \\
  & 0\,dB     & 4.0 & 12.1 & 83.9 & 84.1 & $-0.6$ \\ \midrule
\multirow{4}{*}{Ceiling}
  & measured  & 3.2 & 20.9 & 92.4 & 92.4 & $-1.4$ \\
  & $-$20\,dB & 1.8 & 11.7 & 95.7 & 95.7 & $-0.5$ \\
  & $-$10\,dB & 3.3 & 22.3 & 92.0 & 92.0 & $-1.5$ \\
  & 0\,dB     & 2.2 & 14.2 & 89.2 & 89.3 & $-1.3$ \\
\bottomrule
\end{tabular*}
\vskip -0.1in
\end{table}

Table~\ref{tab:window} shows the results. Without outside speech, exact-match accuracy on these mixtures is 96.6\% with the dashboard array and 99.1\% with the ceiling array, and 1.1\% and 0.1\% of silent seats are falsely declared active. With the dashboard array, a silent window seat is falsely declared active in 3.5--12.1\% of mixtures, and exact-match accuracy drops to 90.2\% at the measured level and 83.9\% when outside speech is as loud as the speech inside. The ceiling array rejects outside speech less well: the window seat is falsely declared active in 11.7--22.3\% of mixtures, and exact-match accuracy is 92.4\% at the measured level. With this array, about two thirds of the false alarms come through the front-passenger window, mostly while the rear-right occupant, on the same side, is speaking.

\section{{Ablation studies on speaker separation}}\label{sec:ablation}

{\textbf{Detection head and backbone.} Table~\ref{tab:head} separates the contribution of the detection head from that of the backbone. The detection head improves every backbone, e.g., from 86.8\% to 96.3\% for our backbone on the dashboard. With the same head, a DSENet with the same number of parameters reaches 96.0\% on the dashboard and 98.2\% on the ceiling, compared with 96.3\% and 99.0\% for ours, while taking 8.6 times longer on a CPU. DSENet in its official configuration with our head {is more} accurate  but 21 times slower than ours.}

\begin{table}[t]
\centering
\footnotesize
\caption{\textnormal{Contribution of the detection head and the backbone: mean exact-match accuracy (\%) on the same mixtures as Table~\ref{tab:methods}. Energy: a seat is active if its output energy exceeds a threshold; Head: our detection head, which for DSENet is trained on top of the frozen backbone. Thresholds are chosen on training mixtures. DSENet (smaller) reduces the width of DSENet to the number of parameters of our backbone. Time: CPU time to process 2\,s of audio for five seats with a single thread on an Intel Xeon Gold 6230.}}
\vskip -0.15in
\label{tab:head}
\setlength{\tabcolsep}{1.5pt}
\begin{tabular*}{\columnwidth}{@{\extracolsep{\fill}}lcccccc}
\toprule
 & & & \multicolumn{2}{c}{Dashboard} & \multicolumn{2}{c}{Ceiling} \\ \cmidrule(lr){4-5} \cmidrule(lr){6-7}
Backbone & \shortstack{Params\\(M)} & \shortstack{Time\\(s)} & Energy & Head & Energy & Head \\ \midrule
Ours & 0.72 & 1.89 & 86.8 & 96.3 & 97.0 & 99.0 \\
DSENet (smaller) & 0.71 & 16.2 & 86.6 & 96.0 & 97.9 & 98.2 \\
DSENet (official) & 2.89 & 40.5 & 89.7 & 98.5 & 97.9 & 99.5 \\
\bottomrule
\end{tabular*}
\vskip -0.15in
\end{table}

{\noindent{\textbf{Separating the seats jointly.} Table~\ref{tab:joint} adds the components of the joint separation (\S\ref{sec:sepnet}) one at a time. All models are trained on the loudspeaker recordings, before position augmentation and fine-tuning, and use energy thresholding without the detection head; thresholds are chosen on training mixtures.  Seat attention raises exact-match accuracy and SI-SDRi. The rest output and mixture consistency then keep speech out of empty seats, lowering their output level by another 2.8 and 6.4\,dB and raising the accuracy to 86.8\% and 98.6\% (a third fewer errors on the ceiling), while SI-SDRi remains similar.}}

\begin{table}[t]
\centering
\footnotesize
\caption{\textnormal{Ablation of the joint separation of the seats: per-seat queries, joint queries with seat attention, and adding the rest output and mixture consistency (MC). Acc.: mean exact-match accuracy (\%). Empty-seat leak: average output energy of the seats with no talker, relative to the mixture (dB); lower means less speech leaks into empty seats. Same mixtures as Table~\ref{tab:methods}.}}
\vskip -0.15in
\label{tab:joint}
\setlength{\tabcolsep}{3pt}
\begin{tabular*}{\columnwidth}{@{\extracolsep{\fill}}lcccc}
\toprule
 & \multicolumn{2}{c}{Dashboard} & \multicolumn{2}{c}{Ceiling} \\ \cmidrule(lr){2-3} \cmidrule(lr){4-5}
Design & Acc. & \makecell{Empty-seat\\leak (dB)} & Acc. & \makecell{Empty-seat\\leak (dB)} \\ \midrule
Per-seat & 75.2 & $-39.0$ & 91.5 & $-46.7$ \\
+ Seat attention & 86.4 & $-42.8$ & 97.9 & $-47.5$ \\
+ Rest \& MC & 86.8 & $-45.6$ & 98.6 & $-53.9$ \\
\bottomrule
\end{tabular*}
\vskip -0.1in
\end{table}

\noindent{\textbf{Fine-tuning with real talkers.} On the real-talker mixtures of Table~\ref{tab:talkers}, whose talkers are not used for fine-tuning, fine-tuning on real talkers improves the exact-match accuracy from 95.9\% to 96.8\% with the dashboard array and from 93.4\% to 95.1\% with the ceiling array, and SI-SDRi from 8.6 to 10.6\,dB and from 13.7 to 15.3\,dB.}

\section{Per-conversation grouping accuracy}\label{app:perconv}

Table~\ref{tab:perconv} shows the per-conversation grouping accuracies. 
\begin{table}[h]
  \centering
  \footnotesize
  \caption{\textnormal{Per-conv accuracy (\%) for the static scenes and switches of Fig.~\ref{fig:grouping}a and c.}}
  \label{tab:perconv}
  \setlength{\tabcolsep}{2pt}
  \begin{tabular*}{\columnwidth}{@{\extracolsep{\fill}}lcccc}
    \toprule
     & DeepSeek & Timing only & Text only & Ours \\
    \midrule
    \multicolumn{5}{l}{\textit{Static scenes}} \\
    Normal            & 91.2 & 86.5 & 86.2 & \textbf{93.9} \\
    Similar topics    & 87.0 & 84.3 & 82.2 & \textbf{91.7} \\
    Crosstalk         & 84.1 & 73.2 & 79.1 & \textbf{92.4} \\
    Crosstalk + ASR   & 85.2 & 73.4 & 78.3 & \textbf{89.9} \\
    \midrule
    \multicolumn{5}{l}{\textit{After a switch}} \\
    Before            & 89.3 & 88.3 & 84.8 & \textbf{93.3} \\
    0--10\,s          & 64.8 & 52.8 & 61.2 & \textbf{68.8} \\
    10--20\,s         & 71.2 & 68.2 & 74.8 & \textbf{81.9} \\
    20--30\,s         & 76.9 & 82.5 & 85.3 & \textbf{87.2} \\
    30--40\,s         & 81.5 & 89.0 & \textbf{91.7} & 91.0 \\
    40--50\,s         & 85.4 & 91.5 & 93.4 & \textbf{93.9} \\
    50--60\,s         & 90.4 & 92.5 & 93.5 & \textbf{94.5} \\
    \bottomrule
  \end{tabular*}
\end{table}

\section{Error analysis in dynamic settings}\label{sec:dynamicerroranalysis}

\begin{figure}[t]
  \centering
  \includegraphics[width=\columnwidth]{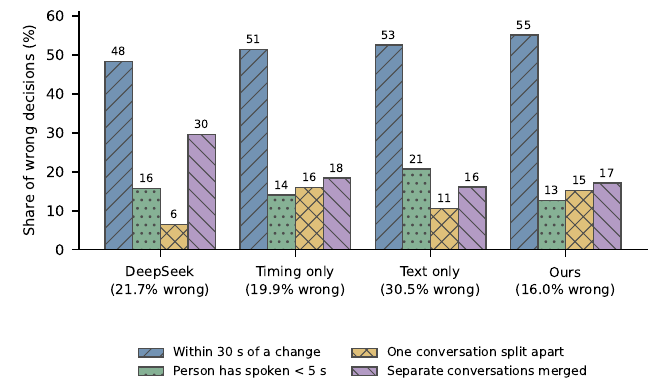}
  \vskip -0.15in
  \caption{\textnormal{Causes of wrong decisions on dynamic events, as a share of the wrong decisions of each method; the error rate of each method is given below its name.}}
  \vskip -0.15in
  \label{fig:grouping_errors}
\end{figure}

{Fig.~\ref{fig:grouping_errors} breaks down the wrong decisions on dynamic events in~\xref{sec:eval_dynamic} by their main cause. For every method, about half of the errors occur within 30\,s of a change in membership, before the transcript shows enough of the new grouping. Our model makes the fewest errors overall (16.0\% of the decisions, against 19.9--30.5\%). DeepSeek more often merges separate conversations into one, including a one-sided phone call (30\% of its errors), in line with its lower accuracy on splits and phone swaps. Text only more often errs on participants who have spoken for less than 5\,s (21\%), where the timing of their turns would help.}

\section{{Model size ablation}}\label{app:size}

\begin{table}[t]
\centering
\footnotesize
\caption{\textnormal{Grouping accuracy (All, \%) on static scenes. All models fine-tuned with the same data and procedure. Time: one grouping decision with four threads on an Intel Xeon Gold 6230 CPU; decisions are made every 10\,s.}}
\vskip -0.15in
\label{tab:size}
\setlength{\tabcolsep}{1.5pt}
\begin{tabular*}{\columnwidth}{@{\extracolsep{\fill}}lcccccc}
\toprule
Model & Normal & \makecell{Similar\\topics} & Crosstalk & \makecell{Crosstalk\\+ ASR} & Mean & \makecell{Time\\(s)} \\ \midrule
0.6B (ours) & 90.7 & 89.3 & 87.6 & 82.2 & 87.5 & 4.5 \\
1.7B & 91.2 & 89.6 & 88.6 & 85.2 & 88.7 & 10.9 \\
4B & 93.2 & 91.8 & 89.0 & 86.2 & 90.0 & 24.0 \\
\bottomrule
\end{tabular*}
\vskip -0.1in
\end{table}

{We fine-tune Qwen3-0.6B, 1.7B and 4B with the same data and procedure and evaluate them on the static scenes (Table~\ref{tab:size}). Larger models are slightly more accurate, but the gain is small.}

\section{{Downstream question answering}}\label{app:qa}
{\textbf{Questions.} We take decision times at which at least two conversations are active, from both the static test scenes (normal and crosstalk) and the in-car recordings, so that the questions also cover real conditions in the car. Synthetic questions use the per-stream transcripts of the grouping evaluation; in-car questions use the transcripts produced by our full system. Each input is the transcript of the preceding 150\,s in the same format as the grouping input (\S\ref{sec:grouping}). Qwen3-32B reads the reference transcripts of the asker's conversation and of the other conversation and writes a question, four short options, and the sentences that support the correct option and the option from the other conversation. We check automatically that the supporting sentence appears verbatim in the asker's conversation and is spoken by a participant other than the asker, that the sentence behind the option from the other conversation appears only in that conversation, and that the question does not name a seat. Qwen3-32B then checks every option against the asker's conversation without being told the intended answer, and we keep a question only if exactly one option is supported (186 of 245). {One annotator manually checked 30 randomly sampled question-answer pairs, with 100\% agreement.}}

{\textbf{Answering.} Both models run locally with greedy decoding; the answer is the option letter with the highest probability. The predicted conversation is the group containing the asker in the output of our grouping model at the same decision time. For the single-microphone input, in-car questions use the signal of the array's reference microphone.}

%% file: refs.bib
@inproceedings{aoki2003madhatter,
  author    = {Paul M. Aoki and Matthew Romaine and Margaret H. Szymanski and James D. Thornton and Daniel Wilson and Allison Woodruff},
  title     = {The Mad Hatter's Cocktail Party: A Social Mobile Audio Space Supporting Multiple Simultaneous Conversations},
  booktitle = {Proceedings of the ACM SIGCHI Conference on Human Factors in Computing Systems (CHI)},
  year      = {2003},
  note      = {arXiv:cs/0304002}
}

@article{nguyen2025mcorec,
  author  = {Thai-Binh Nguyen and Katerina Zmolikova and Pingchuan Ma and Ngoc Quan Pham and Christian Fuegen and Alexander Waibel},
  title   = {A Cocktail-Party Benchmark: Multi-Modal Dataset and Comparative Evaluation Results},
  journal = {arXiv preprint arXiv:2510.23276},
  year    = {2025}
}

@misc{jiang2026ustc,
      title={The USTC-NERCSLIP Systems for the CHiME-9 MCoRec Challenge}, 
      author={Ya Jiang and Ruoyu Wang and Jingxuan Zhang and Jun Du and Yi Han and Zihao Quan and Hang Chen and Yeran Yang and Kongzhi Zheng and Zhuo Chen and Yanhui Tu and Shutong Niu and Changfeng Xi and Mengzhi Wang and Zhongbin Wu and Jieru Chen and Henghui Zhi and Weiyi Shi and Shuhang Wu and Genshun Wan and Jia Pan and Jianqing Gao},
      year={2026},
      eprint={2603.01415},
      archivePrefix={arXiv},
      primaryClass={eess.AS},
      url={https://arxiv.org/abs/2603.01415}, 
}

@inproceedings{klement2026but,
  author    = {Dominik Klement and Alexander Polok and Nguyen Hai Phong and Prachi Singh and Luk{\'a}{\v{s}} Burget},
  title     = {{BUT} System Description for {CHiME-9} {MCoRec} Challenge},
  booktitle = {9th CHiME Speech Separation and Recognition Challenge (CHiME 2026)},
  year      = {2026},
  note      = {arXiv:2604.27436}
}

@inproceedings{li2026gaze,
  author    = {Zhengyang Li and Aziz Hakiri and Zehang Wu and Thomas Graave and Ernst Seidel and Yihui Fu and Bj{\"o}rn M{\"o}ller and Patrick Blumenberg and Tim Fingscheidt},
  title     = {Conversation Clustering by Mutual Gaze Estimation and {AV-ASR} by Dual Model Output Fusion},
  booktitle = {9th CHiME Speech Separation and Recognition Challenge (CHiME 2026)},
  year      = {2026}
}

@inproceedings{chen2024tce,
  author    = {Tuochao Chen and Qirui Wang and Bohan Wu and Malek Itani and Sefik Emre Eskimez and Takuya Yoshioka and Shyamnath Gollakota},
  title     = {Target Conversation Extraction: Source Separation using Turn-Taking Dynamics},
  booktitle = {Proceedings of Interspeech},
  year      = {2024}
}

@inproceedings{hu2025proactive,
  author    = {Guilin Hu and Malek Itani and Tuochao Chen and Shyamnath Gollakota},
  title     = {Proactive Hearing Assistants that Isolate Egocentric Conversations},
  booktitle = {Proceedings of the 2025 Conference on Empirical Methods in Natural Language Processing (EMNLP)},
  pages     = {25378--25395},
  year      = {2025}
}

@article{he2026cohear,
author = {He, Lixing and Guo, Yunqi and Yan, Zhenyu and Xing, Guoliang},
title = {CoHear: Conversation Enhancement via Multi-earphone Collaboration},
year = {2026},
issue_date = {March 2026},
publisher = {Association for Computing Machinery},
address = {New York, NY, USA},
volume = {10},
number = {1},
url = {https://doi.org/10.1145/3789685},
doi = {10.1145/3789685},
journal = {Proc. ACM Interact. Mob. Wearable Ubiquitous Technol.},
month = mar,
articleno = {2},
numpages = {29}
}

@misc{meta2025conversationfocus,
  author       = {{Meta}},
  title        = {Updates to {Meta AI} Glasses: Conversation Focus, {Spotify} Integration, and More},
  howpublished = {Meta Newsroom},
  month        = dec,
  year         = {2025}
}

@inproceedings{veluri2023semantic,
  author    = {Bandhav Veluri and Malek Itani and Justin Chan and Takuya Yoshioka and Shyamnath Gollakota},
  title     = {Semantic Hearing: Programming Acoustic Scenes with Binaural Hearables},
  booktitle = {Proceedings of the 36th Annual ACM Symposium on User Interface Software and Technology (UIST)},
  year      = {2023}
}

@inproceedings{veluri2024lookonce,
  author    = {Bandhav Veluri and Malek Itani and Tuochao Chen and Takuya Yoshioka and Shyamnath Gollakota},
  title     = {Look Once to Hear: Target Speech Hearing with Noisy Examples},
  booktitle = {Proceedings of the CHI Conference on Human Factors in Computing Systems (CHI)},
  year      = {2024}
}

@article{chen2024soundbubbles,
  author  = {Tuochao Chen and Malek Itani and Sefik Emre Eskimez and Takuya Yoshioka and Shyamnath Gollakota},
  title   = {Hearable Devices with Sound Bubbles},
  journal = {Nature Electronics},
  year    = {2024}
}

@inproceedings{oh2026aurchestra,
  author    = {Seunghyun Oh and Malek Itani and Aseem Gauri and Shyamnath Gollakota},
  title     = {Fine-grained Soundscape Control for Augmented Hearing},
  booktitle = {Proceedings of the 24th Annual International Conference on Mobile Systems, Applications and Services (MobiSys)},
  year      = {2026},
  doi       = {10.1145/3745756.3809210}
}

@inproceedings{chen2020css,
  author    = {Zhuo Chen and Takuya Yoshioka and Liang Lu and Tianyan Zhou and Zhong Meng and Yi Luo and Jian Wu and Xiong Xiao and Jinyu Li},
  title     = {Continuous Speech Separation: Dataset and Analysis},
  booktitle = {IEEE International Conference on Acoustics, Speech and Signal Processing (ICASSP)},
  pages     = {7284--7288},
  year      = {2020}
}

@article{wang2026ctr,
  author  = {Zhong-Qiu Wang and Samuele Cornell},
  title   = {Cross-Talk Speech Reduction, by Separation, for Separation},
  journal = {arXiv preprint arXiv:2605.19695},
  year    = {2026}
}

@article{chen2025lszone,
  author  = {Jun Chen and Shichao Hu and Jiuxin Lin and Wenjie Li and Zihan Zhang and Xingchen Li and JinJiang Liu and Longshuai Xiao and Chao Weng and Lei Xie and Zhiyong Wu},
  title   = {{LSZone}: A Lightweight Spatial Information Modeling Architecture for Real-time In-car Multi-zone Speech Separation},
  journal = {arXiv preprint arXiv:2510.10687},
  year    = {2025}
}

@article{wang2024diarizationlm,
  author  = {Quan Wang and Yiling Huang and Guanlong Zhao and Evan Clark and Wei Xia and Hank Liao},
  title   = {{DiarizationLM}: Speaker Diarization Post-Processing with Large Language Models},
  journal = {arXiv preprint arXiv:2401.03506},
  year    = {2024}
}

@article{lin2026speakerreasoner,
  author  = {Zhennan Lin and Shuai Wang and Zhaokai Sun and Pengyuan Xie and Chuan Xie and Jie Liu and Qiang Zhang and Lei Xie},
  title   = {{Speaker-Reasoner}: Scaling Interaction Turns and Reasoning Patterns for Timestamped Speaker-Attributed {ASR}},
  journal = {arXiv preprint arXiv:2604.03074},
  year    = {2026}
}

@article{tawara2026whospoke,
  author  = {Naohiro Tawara and Samuele Cornell and Alexander Polok and Marc Delcroix and Luk{\'a}{\v{s}} Burget and Shinji Watanabe},
  title   = {Who Spoke What When? Evaluating Spoken Language Models for Conversational {ASR} with Semantic and Overlap-Aware Metrics},
  journal = {arXiv preprint arXiv:2603.22709},
  year    = {2026}
}

@inproceedings{elsner2008disentanglement,
  author    = {Micha Elsner and Eugene Charniak},
  title     = {You Talking to Me? {A} Corpus and Algorithm for Conversation Disentanglement},
  booktitle = {Proceedings of ACL-08: HLT},
  year      = {2008}
}

@inproceedings{kummerfeld2019disentanglement,
  author    = {Jonathan K. Kummerfeld and Sai R. Gouravajhala and Joseph J. Peper and Vignesh Athreya and Chulaka Gunasekara and Jatin Ganhotra and Siva Sankalp Patel and Lazaros C. Polymenakos and Walter S. Lasecki},
  title     = {A Large-Scale Corpus for Conversation Disentanglement},
  booktitle = {Proceedings of the 57th Annual Meeting of the Association for Computational Linguistics (ACL)},
  pages     = {3846--3856},
  year      = {2019}
}

@article{sacks1974turntaking,
  author  = {Harvey Sacks and Emanuel A. Schegloff and Gail Jefferson},
  title   = {A Simplest Systematics for the Organization of Turn-Taking for Conversation},
  journal = {Language},
  volume  = {50},
  number  = {4},
  pages   = {696--735},
  year    = {1974}
}

@article{stivers2009universals,
  author  = {Tanya Stivers and N. J. Enfield and Penelope Brown and Christina Englert and Makoto Hayashi and Trine Heinemann and Gertie Hoymann and Federico Rossano and Jan Peter de Ruiter and Kyung-Eun Yoon and Stephen C. Levinson},
  title   = {Universals and Cultural Variation in Turn-Taking in Conversation},
  journal = {Proceedings of the National Academy of Sciences},
  volume  = {106},
  number  = {26},
  pages   = {10587--10592},
  year    = {2009}
}

@article{egbert1997schisming,
  author  = {Maria M. Egbert},
  title   = {Schisming: The Collaborative Transformation from a Single Conversation to Multiple Conversations},
  journal = {Research on Language and Social Interaction},
  volume  = {30},
  number  = {1},
  pages   = {1--51},
  year    = {1997}
}

@misc{jarvis,
      title={Jarvis: A Proactive Speech Agent for Multi-Party Conversations}, 
      author={Seunghyun Oh and Hirotaka Hiraki and Shuyue Stella Li and Yulia Tsvetkov and Shyamnath Gollakota},
      year={2026},
      eprint={2610.07506},
      archivePrefix={arXiv},
      primaryClass={cs.HC},
      url={https://arxiv.org/abs/2610.07506}, 
}

@inproceedings{chen2025llamapie,
  author    = {Tuochao Chen and Nicholas Batchelder and Alisa Liu and Noah A. Smith and Shyamnath Gollakota},
  title     = {{LlamaPIE}: Proactive In-Ear Conversation Assistants},
  booktitle = {Findings of the Association for Computational Linguistics: ACL 2025},
  pages     = {13801--13824},
  year      = {2025}
}

@inproceedings{mitra2026moderatorlm,
  author    = {Soumyajit Mitra and Prabhat Pandey and Abhinav Jain and Shanmukha Sahith and K V Vijay Girish},
  title     = {Adaptive Turn-Taking for Real-time Multi-Party Voice Agents},
  booktitle = {Proceedings of Interspeech},
  year      = {2026},
  note      = {arXiv:2606.13544}
}

@inproceedings{han2025cabinsep,
  author    = {Runduo Han and Yanxin Hu and Yihui Fu and Zihan Zhang and Yukai Jv and Li Chen and Lei Xie},
  title     = {{CabinSep}: {IR}-Augmented Mask-Based {MVDR} for Real-Time In-Car Speech Separation with Distributed Heterogeneous Arrays},
  booktitle = {Proceedings of Interspeech},
  year      = {2025},
  note      = {arXiv:2509.01399}
}

@inproceedings{wang2024icmc,
  author    = {He Wang and Pengcheng Guo and Yue Li and Ao Zhang and Jiayao Sun and Lei Xie and Wei Chen and Pan Zhou and Hui Bu and Xin Xu and Binbin Zhang and Zhuo Chen and Jian Wu and Longbiao Wang and Eng Siong Chng and Sun Li},
  title     = {{ICMC-ASR}: The {ICASSP} 2024 In-Car Multi-Channel Automatic Speech Recognition Challenge},
  booktitle = {IEEE International Conference on Acoustics, Speech and Signal Processing Workshops (ICASSPW)},
  year      = {2024}
}

@misc{cerence2025assistant,
  author       = {{Cerence}},
  title        = {Cerence Assistant},
  howpublished = {Product page, \url{https://www.cerence.com/platforms/cerence-assistant}},
  year         = {2025}
}

@article{kothapally2022melsubband,
  author  = {Vinay Kothapally and Yong Xu and Meng Yu and Shi-Xiong Zhang and Dong Yu},
  title   = {Deep Neural Mel-Subband Beamformer for In-car Speech Separation},
  journal = {arXiv preprint arXiv:2211.12590},
  year    = {2022}
}

@inproceedings{patterson2022distance,
  author    = {Katharine Patterson and Kevin Wilson and Scott Wisdom and John R. Hershey},
  title     = {Distance-Based Sound Separation},
  booktitle = {Proceedings of Interspeech},
  year      = {2022}
}

@misc{apple2026carplay,
  author       = {{Apple}},
  title        = {{CarPlay} Developer Guide},
  howpublished = {Apple Developer, revision of February 2026},
  year         = {2026}
}

@inproceedings{yang2011driverphone,
  author    = {Jie Yang and Simon Sidhom and Gayathri Chandrasekaran and Tam Vu and Hongbo Liu and Nicolae Cecan and Yingying Chen and Marco Gruteser and Richard P. Martin},
  title     = {Detecting Driver Phone Use Leveraging Car Speakers},
  booktitle = {Proceedings of the 17th Annual International Conference on Mobile Computing and Networking (MobiCom)},
  pages     = {97--108},
  year      = {2011}
}

@inproceedings{tfmlpnet,

author={Itani, Malek and Chen, Tuochao and Gollakota, Shyamnath},
booktitle={Clarity Challenge, InterSpeech},
title={TF-MLPNet: Tiny Real-Time Neural Speech Separation},
year={2025}

}

@article{hietala2026sdv,
  author  = {Heidi Hietala and Nirnaya Tripathi and Prabhash Rathnayake and Yueqiang Xu and Tero P{\"a}iv{\"a}rinta and Ella Peltonen},
  title   = {Software-Defined Vehicle Ecosystems in Transformation -- A Systematic Literature Review},
  journal = {arXiv preprint arXiv:2604.16319},
  year    = {2026}
}

@article{liotou2026sdv,
  author  = {Eirini Liotou and Dimitra Tzelalidou and Gerasimos Christodoulou},
  title   = {The Rise of the Software-Defined Vehicle: Architectures, Enabling Technologies, and Future Opportunities},
  journal = {arXiv preprint arXiv:2605.30001},
  year    = {2026}
}

@misc{mobileaifactory,
      title={Mobile AI Factory: Building Specialized Language Models for Your Mobile Device}, 
      author={Evan Li and Krishna Deshpande and Wen Cheng and Shyamnath Gollakota},
      year={2026},
      eprint={2611.13509},
      archivePrefix={arXiv},
      primaryClass={cs.CL},
      url={https://arxiv.org/abs/2611.13509}, 
}

@INPROCEEDINGS{waveformer,
  author={Veluri, Bandhav and Chan, Justin and Itani, Malek and Chen, Tuochao and Yoshioka, Takuya and Gollakota, Shyamnath},
  booktitle={ICASSP 2023 - 2023 IEEE International Conference on Acoustics, Speech and Signal Processing (ICASSP)}, 
  title={Real-Time Target Sound Extraction}, 
  year={2023},
  volume={},
  number={},
  pages={1-5},
  doi={10.1109/ICASSP49357.2023.10094573}}

@inproceedings{lee2013sociophone,
  author    = {Youngki Lee and Chulhong Min and Chanyou Hwang and Jaeung Lee and Inseok Hwang and Younghyun Ju and Chungkuk Yoo and Miri Moon and Uichin Lee and Junehwa Song},
  title     = {{SocioPhone}: Everyday Face-to-Face Interaction Monitoring Platform Using Multi-Phone Sensor Fusion},
  booktitle = {Proceedings of the 11th Annual International Conference on Mobile Systems, Applications, and Services (MobiSys)},
  pages     = {375--388},
  year      = {2013},
  doi       = {10.1145/2462456.2465426}
}

@inproceedings{sieve2020,
  author    = {Shu Wang and Jiahao Cao and Kun Sun and Qi Li},
  title     = {{SIEVE}: Secure In-Vehicle Automatic Speech Recognition Systems},
  booktitle = {Proceedings of the 23rd International Symposium on Research in Attacks, Intrusions and Defenses (RAID)},
  pages     = {365--379},
  publisher = {USENIX Association},
  year      = {2020}
}

@article{acousticswarm,
author = {Itani, Malek and Chen, Tuochao and Yoshioka, Takuya and Gollakota, Shyamnath},
year = {2023},
month = {09},
pages = {},
title = {Creating speech zones with self-distributing acoustic swarms},
volume = {14},
journal = {Nature Communications},
doi = {10.1038/s41467-023-40869-8}
}

@inproceedings{spatialtranslation,
author = {Chen, Tuochao and Wang, Qirui and He, Runlin and Gollakota, Shyamnath},
title = {Spatial Speech Translation: Translating Across Space With Binaural Hearables},
year = {2025},
isbn = {9798400713941},
publisher = {Association for Computing Machinery},
address = {New York, NY, USA},
url = {https://doi.org/10.1145/3706598.3713745},
doi = {10.1145/3706598.3713745},
booktitle = {Proceedings of the 2025 CHI Conference on Human Factors in Computing Systems},
articleno = {352},
numpages = {19},
location = {Yokohama, Japan},
series = {CHI '25}
}

@inproceedings{perez2018film,
  author    = {Ethan Perez and Florian Strub and Harm de Vries and Vincent Dumoulin and Aaron Courville},
  title     = {{FiLM}: Visual Reasoning with a General Conditioning Layer},
  booktitle = {Proceedings of the AAAI Conference on Artificial Intelligence},
  year      = {2018}
}

@misc{apple,
title={Audio Intelligence
Privacy Overview},
author={Apple},
year={2026},
url={https://www.apple.com/privacy/docs/Audio_Intelligence_Privacy_Overview_Sep_2026.pdf}

}

@article{naturecomms,
  title   = { Distance-Selective Auditory Augmentation on Wireless Hearables },
  author  = {Malek Itani and  Tuochao Chen and Arun Raghavan and  Riya Yerramilli and  Andrea Chen and Gavriel Kohlberg and Shyam Gollakota },
  journal = {Nature Communications},
  year    = {2026}
}

@inproceedings{carletta2005ami,
  author    = {Jean Carletta and Simone Ashby and Sebastien Bourban and Mike Flynn and Mael Guillemot and Thomas Hain and Jaroslav Kadlec and Vasilis Karaiskos and Wessel Kraaij and Melissa Kronenthal and Guillaume Lathoud and Mike Lincoln and Agnes Lisowska and Iain McCowan and Wilfried Post and Dennis Reidsma and Pierre Wellner},
  title     = {The {AMI} Meeting Corpus: A Pre-announcement},
  booktitle = {Proceedings of the International Workshop on Machine Learning for Multimodal Interaction (MLMI)},
  series    = {Lecture Notes in Computer Science},
  volume    = {3869},
  pages     = {28--39},
  year      = {2006}
}

@article{reece2023candor,
  author  = {Andrew Reece and Gus Cooney and Peter Bull and Christine Chung and Bryn Dawson and Casey Fitzpatrick and Tamara Glazer and Dean Knox and Alex Liebscher and Sebastian Marin},
  title   = {The {CANDOR} Corpus: Insights from a Large Multimodal Dataset of Naturalistic Conversation},
  journal = {Science Advances},
  volume  = {9},
  number  = {13},
  pages   = {eadf3197},
  year    = {2023}
}

@article{agrawal2025seamless,
  author  = {Vasu Agrawal and others},
  title   = {Seamless Interaction: Dyadic Audiovisual Motion Modeling and Large-Scale Dataset},
  journal = {arXiv preprint arXiv:2506.22554},
  year    = {2025}
}

@inproceedings{si2023spokenwoz,
  author    = {Shuzheng Si and Wentao Ma and Haoyu Gao and Yuchuan Wu and Ting-En Lin and Yinpei Dai and Hangyu Li and Rui Yan and Fei Huang and Yongbin Li},
  title     = {{SpokenWOZ}: A Large-Scale Speech-Text Benchmark for Spoken Task-Oriented Dialogue Agents},
  booktitle = {Advances in Neural Information Processing Systems (NeurIPS)},
  volume    = {36},
  pages     = {39088--39118},
  year      = {2023}
}

@inproceedings{reimers2019sbert,
  author    = {Nils Reimers and Iryna Gurevych},
  title     = {{Sentence-BERT}: Sentence Embeddings using Siamese {BERT}-Networks},
  booktitle = {Proceedings of the 2019 Conference on Empirical Methods in Natural Language Processing and the 9th International Joint Conference on Natural Language Processing (EMNLP-IJCNLP)},
  pages     = {3982--3992},
  year      = {2019}
}

@article{qwen2026qwen3asr,
  author  = {{Qwen Team}},
  title   = {{Qwen3-ASR} Technical Report},
  journal = {arXiv preprint arXiv:2601.21337},
  year    = {2026}
}

@article{deepseek2026v4,
  author  = {{DeepSeek-AI}},
  title   = {{DeepSeek-V4}: Towards Highly Efficient Million-Token Context Intelligence},
  journal = {arXiv preprint arXiv:2606.19348},
  year    = {2026}
}

@misc{deepseek2026v41flash,
  author       = {{DeepSeek-AI}},
  title        = {{DeepSeek-V4.1-Flash-1017}},
  howpublished = {\url{https://huggingface.co/deepseek-ai/DeepSeek-V4.1-Flash-1017}},
  month        = oct,
  year         = {2026}
}
